\documentclass[aps,prd,reprint,onecolumn,notitlepage,11pt,floatfix,superscriptaddress]{revtex4-2}
\usepackage{amsmath,amssymb,amsthm,mathrsfs,bm,booktabs,graphicx,placeins,needspace,hyperref,microtype}
\hypersetup{hidelinks,pdfauthor={Jun Peng and Xing-Hui Feng},pdftitle={Universal Master Equations for Schwarzschild Perturbations in Higher-Curvature EFTs}}
\numberwithin{equation}{section}

\newtheorem{proposition}{Proposition}
\newcommand{\dd}{\mathrm d}
\newcommand{\RR}{\mathbb R}
\newcommand{\eps}{\epsilon}
\newcommand{\Tr}{\operatorname{tr}}
\newcommand{\Ree}{\operatorname{Re}}

\newcommand{\ceentry}[3]{\noindent\hyperref[#1]{\makebox[2.45em][l]{#2.}#3}\nobreak\dotfill\nobreak\pageref{#1}\par\vspace{3pt}}
\begin{document}
\title{Universal Master Equations for Schwarzschild Perturbations in Higher-Curvature EFTs}
\author{Jun Peng}
\email{junpeng@bjut.edu.cn}
\affiliation{School of Physics and Optoelectronic Engineering, Beijing University of Technology, Beijing 100124, China}
\author{Xing-Hui Feng}
\email{xhfeng@tju.edu.cn}
\affiliation{Center for Joint Quantum Studies and Department of Physics, School of Science, Tianjin University, Tianjin 300350, China}
\date{December 30, 2026}
\begin{abstract}
Two curvature interactions can give the same static black hole and different gravitational perturbations. We derive explicit Regge--Wheeler and Zerilli equations for the Schwarzschild branch of four-dimensional vacuum gravity with any parity-even curvature polynomial without covariant derivatives. At first order in the effective couplings, three functions of the Schwarzschild Weyl eigenvalue determine the quadratic action in a common Weyl representative. One fixes the background and contributes to both potentials. The other two couple to magnetic and radiative curvature and leave the background unchanged. We give frequency-independent potentials for every multipole $\ell\geq2$ and derive them by projecting the curvature corrections onto the sourced Einstein equations. A regular inverse reconstruction relates the master fields to metric perturbations and specifies the conditions for equivalence of the ordinary quasinormal-mode boundary problems. We recover known cubic and quartic results and exhibit a sextic interaction that changes both potentials on an exactly Schwarzschild background at this order.
\end{abstract}
\maketitle
% Reading layout: keep the single-column REVTeX format for long derivations.
\raggedbottom
\clubpenalty=10000
\widowpenalty=10000
\displaywidowpenalty=2000
\medskip
\begin{center}\textbf{CONTENTS}\end{center}
\noindent\begin{minipage}[t]{0.485\linewidth}\small
\ceentry{sec:introduction}{I}{Introduction}
\ceentry{sec:response}{II}{Three curvature responses}
\ceentry{sec:master}{III}{Background and master equations}
\ceentry{app:source}{IV}{Reduction of the metric equations}
\ceentry{sec:derivation}{V}{Derivation of the potentials}
\ceentry{sec:boundary}{VI}{Reconstruction and QNM conditions}
\ceentry{sec:worked}{VII}{Applications and checks}
\ceentry{sec:conclusions}{VIII}{Conclusions}
\end{minipage}\hfill
\begin{minipage}[t]{0.465\linewidth}\small
\ceentry{app:kernel}{A}{Rank and kernel of the response map}
\ceentry{app:rawsource}{B}{Projection of the background source}
\ceentry{app:radiative}{C}{Variation of the radiative action}
\ceentry{app:metric_maps}{D}{Inverse maps and regularity}
\noindent\hyperref[sec:refs]{References}\dotfill\pageref{sec:refs}\par
\end{minipage}
\clearpage
\renewcommand{\baselinestretch}{1.235}\selectfont
\setlength{\abovedisplayskip}{5.1pt plus 1.8pt minus 1.3pt}
\setlength{\belowdisplayskip}{5.1pt plus 1.8pt minus 1.3pt}
\setlength{\abovedisplayshortskip}{3pt plus 1.5pt minus 1pt}
\setlength{\belowdisplayshortskip}{3.5pt plus 1.5pt minus 1pt}
\setlength{\jot}{1.4pt}
\allowdisplaybreaks[1]
\section{Introduction}\label{sec:introduction}
In general relativity (GR), the Regge--Wheeler and Zerilli equations govern odd- and even-parity gravitational perturbations of Schwarzschild black holes \cite{ReggeWheeler,Zerilli}. Their gauge-invariant master fields describe the radiative degrees of freedom \cite{Moncrief,MP}. Quasinormal modes (QNMs) characterize the ringdown in each parity sector \cite{ChandraDetweiler,BertiReview}. Despite their different potentials, the two equations have the same ordinary QNM spectrum \cite{Chandrasekhar75,GlampedakisDarboux,LenziDarboux}. Higher-curvature interactions can break this isospectrality even when they preserve the Schwarzschild geometry \cite{Nakashi}.

In gravitational effective field theory (EFT) the leading changes to the vacuum equations can be organized by curvature degree \cite{Donoghue,Ruhdorfer}. Explicit black hole perturbation equations are known for cubic and quartic interactions \cite{deRham,Cardoso,CanoSlow}, with sourced extensions for binary waveforms and fluxes \cite{CanoWave}. The universal and modified Teukolsky formalisms also accommodate rotation \cite{CanoTeuk,LiTeuk}. A practical difficulty remains even in spherical symmetry. For each new contraction one generally has to vary the interaction, solve for the corrected geometry, and reduce the linearized equations.

Which features of the interaction survive these steps? At first EFT order a metric redefinition removes Ricci-dependent terms in vacuum \cite{BuenoGQTG}. On a static spherical metric, all Weyl contractions of a given degree are proportional to a single function \cite{DeserRyzhov,Bueno}. Some combinations vanish in the spherical field equations \cite{Chen} yet contribute to nonspherical perturbations \cite{Nakashi}. The missing information resides in the second variation of the interaction in directions away from spherical symmetry.

This question also arises when interpreting parametrized deformations of the master equations \cite{ParamRingdown,KimuraParam}. Reconstructions from simulated QNM data illustrate how one may constrain potential and coupling functions \cite{volkel22a,volkel22b}. To associate such deformations with a gravitational theory one needs the relations that a single covariant action imposes across multipoles and parity sectors.

We consider the four-dimensional vacuum action
\begin{equation}
 S=\frac{1}{16\pi G}\int \dd^4x\sqrt{-g}\,[R+\eps\mathcal F(R_{abcd})].\label{action}
\end{equation}
The parity-invariant polynomial $\mathcal F$ includes the higher-curvature coupling constants and contains terms of degree two and higher with no covariant derivatives of curvature. We use $\eps$ to count EFT order and work to first order in the couplings on the asymptotically flat branch continuously connected to Schwarzschild. We fix the ADM mass $M$ (in length units) and the asymptotic normalization of time. Both background curvature and perturbation momenta must remain within the EFT regime.

Three functions suffice. The restriction $F_0$ of the Weyl interaction to Schwarzschild determines the static solution and contributes to both master equations. A radial magnetic response $\mu$ enters only the odd equation. A radiative response $\tau$ enters both. Their dependence on the action is algebraic, and their radial coefficients in the wave equations are universal. The companion Letter~\cite{companion} addresses the information accessible from the spectrum. Parity violation adds two responses that couple the sectors without changing the diagonal operators at first order \cite{ParityOdd}.

Sections~\ref{sec:response} and \ref{sec:master} give everything needed to compute the geometry and the potentials. Sections~\ref{app:source} and \ref{sec:derivation} derive the reduction and its three contributions. Section~\ref{sec:boundary} relates solutions of the wave equations to physical metric perturbations and specifies the QNM boundary conditions. Section~\ref{sec:worked} illustrates the calculation, including the transformation back to the metric of the original action.

\section{Three curvature responses}\label{sec:response}

Our conventions are $(-,+,+,+)$ and $R^a{}_{bcd}=\partial_c\Gamma^a_{db}-\partial_d\Gamma^a_{cb}+\Gamma^a_{ce}\Gamma^e_{db}-\Gamma^a_{de}\Gamma^e_{cb}$. A coefficient of curvature degree $N$ has length dimension $2N-2$ and enters the dimensionless equations divided by $M^{2N-2}$.

\subsection{Weyl representative and curvature invariants}\label{sec:response_types}

Write the Riemann tensor as $C+\mathcal S(R_{ab})$, where $\mathcal S$ is its Ricci part, linear in the symmetric tensor $R_{ab}$. To extract a field redefinition directly from an indexed contraction, regard $C$, the metric and a symmetric tensor $S_{ab}$ as independent algebraic arguments. With $\mathcal F_C(S)=\mathcal F(C+\mathcal S(S))$, the fundamental theorem of calculus gives
\begin{equation*}
 \mathcal F=\mathcal W(C)+R_{ab}T^{ab},\qquad
 \mathcal W(C)=\mathcal F_C(0),\qquad
 T^{ab}=\int_0^1\!\dd s\,
 \left.\frac{\partial\mathcal F_C(S)}{\partial S_{ab}}\right|_{S=sR}.
\end{equation*}
Here $sR$ denotes the tensor $sR_{ab}$ and the derivative acts on a symmetric argument. In four dimensions $R_{ab}T^{ab}=G^{ab}\mathcal K^{\rm R}_{ab}$ with $\mathcal K^{\rm R}_{ab}=T_{ab}-g_{ab}T/2$ and $T=g_{ab}T^{ab}$. Setting $R_{ab}=0$ before variation would miss the terms linear in the Ricci tensor. Instead, the original fields (superscript R) and the Weyl fields (superscript W) are related by
\begin{equation}
 g^{\rm R}_{ab}=g^{\rm W}_{ab}+\eps\mathcal K^{\rm R}_{ab}[g^{\rm W}],\qquad h^{\rm R}_{ab}=h^{\rm W}_{ab}+\eps\delta\mathcal K^{\rm R}_{ab}[h^{\rm W}].\label{eq:Ricci_map}
\end{equation}
Here $\delta\mathcal K^{\rm R}$ is the linearization about the Weyl background. Since $\delta(\sqrt{-g}R)=-\sqrt{-g}\,G^{ab}\delta g_{ab}$ up to a divergence, this substitution cancels $R_{ab}T^{ab}$ through $O(\eps)$ \cite{CriadoPV,BuenoGQTG}. The corrected metric may still have nonzero Ricci curvature. Matter actions, if present, must also be transformed.

The metric redefinition and its linearization are regular in smooth coordinates. The inverse is obtained by reversing the sign of the first-order correction. At degree two, the correction is linear in Ricci curvature and vanishes along with its linearization on GR vacuum backgrounds and vacuum perturbations. For degree $N>2$, the background correction falls at least as the $(N-1)$st power of the curvature at infinity, and the linearization contains at least $N-2$ background curvature factors. Hence the field redefinition approaches the identity at infinity for low-energy perturbations, preserving the ADM mass and time normalization. 

Henceforth we omit the superscript $\rm W$ except when comparing field representatives. Set $y=r_{\rm phys}/M$, $t=t_{\rm phys}/M$, $\hat\omega=M\omega_{\rm phys}$ and $f=1-2/y$. In what follows, curvature tensors and polynomials are dimensionless in these mass units. In particular, $u=y^{-3}$ is the Schwarzschild Weyl eigenvalue. Unless a coupling is factored out as $\eps$ in an example, it is included in the dimensionless polynomial $M^2\mathcal F$.

In the orthonormal frame ordered as $(t,y,\cos\theta,\varphi)$ take $\varepsilon_{\hat0\hat1\hat2\hat3}=+1$ and $e_{123}=+1$, as in Sec.~II A of Ref.~\cite{ParityOdd}. With the left dual ${}^*C_{abcd}=\varepsilon_{ab}{}^{ef}C_{efcd}/2$, the symmetric trace-free tensors are $\mathsf E_{ij}=C_{0i0j}$ and $\mathsf B_{ij}=({}^*C)_{0i0j}=e_i{}^{kl}C_{kl0j}/2$ in frame indices. Reversing the orientation reverses both imaginary invariants and leaves the even responses unchanged. These tensors are equivalent to the null-tetrad data \cite{NewmanPenrose}. The complex Weyl matrix $\mathsf W=\mathsf E+i\mathsf B$ has Schwarzschild value $\mathsf W_0=u\operatorname{diag}(-2,1,1)$. Introduce
\begin{equation}
 \mathsf I=\Tr\mathsf W^2=X+iP,\qquad \mathsf J=\Tr\mathsf W^3=Y+iQ.\label{inv}
\end{equation}
Thus $C_{abcd}C^{abcd}=8X$ and $C_{abcd}({}^*C)^{abcd}=8P$. These four real invariants generate the scalar Weyl polynomials in four dimensions \cite{Ruhdorfer}. We denote the rescaled Weyl representative by $F(X,Y,P,Q)$, invariant under $(P,Q)\mapsto(-P,-Q)$ by spatial parity.
\Needspace{5\baselineskip}
\subsection{Classification of quadratic curvature responses}\label{sec:weyl_expansion}
On Schwarzschild the magnetic Weyl curvature vanishes and the two angular Weyl eigenvalues coincide, so $(X,Y,P,Q)=(6u^2,-6u^3,0,0)$. The background equations probe the interaction along the Schwarzschild family, while linear gravitational perturbations also probe its response to magnetic curvature and angular eigenvalue splitting. We define
\begin{align}
 F_0(u)&=F(6u^2,-6u^3,0,0),\label{respF0}\\*
 \tau(u)&=9uF_Y\big|_0,\label{respTau}\\*
 \mu(u)&=\tau+\left[72u^2 F_{PP}-216u^3 F_{PQ}+162u^4F_{QQ}\right]_0.\label{respMu}
\end{align}
The subscript $0$ denotes evaluation at the Schwarzschild values of the invariants. The notation $F_Y,F_{PP},\ldots$ denotes partial derivatives with respect to the invariants, while a comma followed by $u$ denotes differentiation along the Schwarzschild family.

For any such polynomial, the three functions in Eqs.~\eqref{respF0}--\eqref{respMu} determine its value and its first and second curvature derivatives on Schwarzschild with $u>0$. Two interactions with the same three functions throughout the exterior therefore have the same background and quadratic perturbation actions in the common Weyl representative at the retained EFT order. To see this, write a general complex symmetric trace-free perturbation as
\begin{equation}
 \delta\mathsf W=\begin{pmatrix}-2v&\xi_1&\xi_2\\\xi_1&v+s_1&s_2\\\xi_2&s_2&v-s_1\end{pmatrix}.\label{eq:probe_matrix}
\end{equation}
Here $v,\xi_i,s_i$ are complex perturbations of the Weyl matrix. Write $v=v_R+iv_I$ and set $\boldsymbol\xi^2=\xi_1^2+\xi_2^2$, $\boldsymbol s^2=s_1^2+s_2^2$ (without complex conjugation). To quadratic order,
\begin{align}
 \mathsf I&=6u^2+12uv+6v^2+2\boldsymbol\xi^2+2\boldsymbol s^2,\\*
 \mathsf J&=-6u^3-18u^2v-18uv^2-3u\boldsymbol\xi^2+6u\boldsymbol s^2+O(h^3).
\end{align}
For the magnetic coefficient in the quadratic expansion, write
\begin{equation}
 \beta(u)=\mu(u)-\frac{F_{0,u}}{2u}.
\end{equation}
Spatial parity and differentiation with respect to the Schwarzschild curvature then give
\begin{equation}
 F=F_0+F_{0,u}v_R+\tfrac12F_{0,uu}v_R^2+\beta v_I^2 +\frac{F_{0,u}}{6u}\Ree \boldsymbol\xi^2+\left(\frac{F_{0,u}}{6u}+\tau\right)\Ree \boldsymbol s^2+O(h^3).\label{jet}
\end{equation}
To see why this algebraic statement suffices for the metric action, let $W^A$ denote the ten real components of the Weyl matrix in a smoothly varying orthonormal frame and let $e=\sqrt{-g}$. Along a metric variation, with $F_A$ and $F_{AB}$ denoting derivatives with respect to these components,
\begin{equation*}
 \delta^2(e F)=F\delta^2 e+2\delta e\, F_A\delta W^A
       +e\big(F_{AB}\delta W^A\delta W^B+F_A\delta^2 W^A\big).
\end{equation*}
The quadratic coefficient is half this expression. Equation~\eqref{jet} fixes the last term as well as the Hessian term. Polarization then fixes the bilinear action for arbitrary metric variations, before imposing any wave equation. Conversely, the constant term and the coefficients of $v_I^2$ and $\Ree\boldsymbol s^2$ recover all three functions when $F_0(u)$ is known along the family. This converse concerns the local curvature expansion. Integration by parts and field redefinitions can give further dynamical equivalences.

\subsection{Representative interactions and their physical effects}\label{sec:representative}
For the perturbation calculation it is useful to separate the three contributions explicitly. A local representative with precisely the expansion~\eqref{jet} is
\begin{equation}
 F_{\rm rep}=F_0(q)+\frac{\mu(q)}{144q^2}P^2
   +\frac{\tau(q)}{648q^4}\Ree(\mathsf I^3-6\mathsf J^2),\qquad q=\sqrt{X/6}.
\label{rep}
\end{equation}
For the nonflat background ($u>0$), the invariant expansions are
\begin{equation}
\begin{aligned}
 q&=u+v_R-\frac{v_I^2}{2u}+\frac{\Ree(\boldsymbol\xi^2+\boldsymbol s^2)}{6u}+O(h^3),\\
 P^2&=144u^2v_I^2+O(h^3),\qquad
 \Ree(\mathsf I^3-6\mathsf J^2)=648u^4\Ree\boldsymbol s^2+O(h^3).
\end{aligned}
\end{equation}
Substitution into Eq.~\eqref{rep} reproduces Eq.~\eqref{jet}, including its magnetic coefficient $\beta$. For a homogeneous term of degree $N$, the first curvature derivative scales as $u^{N-1}$ and the second curvature derivative as $u^{N-2}$. Thus the inverse powers in Eq.~\eqref{rep} introduce no singular coefficients in the first-order equations at infinity. We use the representative near the nonflat background, without extending it through $X=0$. 

The magnetic term begins with $\mu v_I^2$. Here $v_I$ is the radial magnetic Weyl perturbation and has odd parity. The Petrov discriminant and its first variation vanish on a type-D background \cite{Baker}. In a principal null frame $(\ell_{\rm NP},n_{\rm NP},m_{\rm NP},\bar m_{\rm NP})$, use the extreme Weyl scalars $\psi_0=-C(\ell_{\rm NP},m_{\rm NP},\ell_{\rm NP},m_{\rm NP})$ and $\psi_4=-C(n_{\rm NP},\bar m_{\rm NP},n_{\rm NP},\bar m_{\rm NP})$, where $C(\cdot,\cdot,\cdot,\cdot)$ denotes contraction of the Weyl tensor with all indices lowered. The leading contribution is $\tau\Ree(\delta\psi_0\delta\psi_4)$. The opposite boost and spin weights of the extreme Weyl scalars make their product invariant under residual frame rescalings and phases. This coupling of radiative curvature affects both parities without sourcing the background. The background response $F_0$ affects the perturbations both through the corrected metric and directly through the curvature variation. Table~\ref{tab:responses} summarizes the three responses.

\begin{table}[!htbp]
\centering\small
\renewcommand{\arraystretch}{1.22}
\caption{Effects of the three curvature responses when varied separately in the common EFT frame. ``Yes'' denotes a contribution for generic interactions. A dash denotes no contribution.}\label{tab:responses}
\smallskip
\setlength{\tabcolsep}{8pt}
\begin{tabular}{@{}lp{.40\linewidth}ccc@{}}\toprule
Response & Physical origin & Metric & Odd & Even\\\midrule
$F_0$ & Background curvature interaction & Yes & Yes & Yes\\
$\mu$ & Radial magnetic Weyl curvature & --- & Yes & ---\\
$\tau$ & Coupling of radiative Weyl curvature & --- & Yes & Yes\\\bottomrule
\end{tabular}
\end{table}

\subsection{Direct evaluation and independence}\label{sec:probes}
The responses can also be read off from an indexed contraction without first expanding it in invariant monomials. In an orthonormal frame reconstruct $C_{abcd}$ using $C_{0i0j}=\mathsf E_{ij}$, $C_{ij0k}=e_{ijm} \mathsf B_{mk}$ and $C_{ijkl}=-e_{ijm}e_{kln} \mathsf E_{mn}$. Write $\Phi(v_I,s_1)$ for the value of the contraction on $\mathsf W_0+\delta\mathsf W$, using Eq.~\eqref{eq:probe_matrix} with real $s_1$ and $v_R=\xi_1=\xi_2=s_2=0$. Equation~\eqref{jet} gives
\begin{equation}
 F_0=\Phi(0,0),\qquad
 \mu=\tfrac12\left.\partial_{v_I}^2\Phi\right|_{v_I=s_1=0}+\frac{F_{0,u}}{2u},
 \qquad \tau=\tfrac12\left.\partial_{s_1}^2\Phi\right|_{v_I=s_1=0}-\frac{F_{0,u}}{6u}.
 \label{eq:probes}
\end{equation}
The derivatives of $\Phi$ are taken at fixed $u$. The $F_{0,u}$ terms remove contributions already contained in $F_0(q)$. For example, the cubic contraction in Sec.~\ref{sec:example_action} gives, with $u_c=u+i v_I$,
\begin{equation*}
 \Phi=-16\Ree(-6u_c^3+6u_c s_1^2)
     =96u^3-288u\,v_I^2-96u\,s_1^2 .
\end{equation*}
The two quadratic coefficients differ, yet Eq.~\eqref{eq:probes} gives $\mu=\tau=-144u$. Reading either coefficient directly as a response would count part of $F_0$ twice.

\noindent\textit{Rank at fixed degree.}---\label{sec:rank}For a homogeneous Weyl polynomial of curvature degree $N$ the responses take the form
$(F_0,\mu,\tau)=(c_0u^N,c_\mu u^{N-2},c_\tau u^{N-2})$.
Let $\mathcal R_N$ map the polynomial to $(c_0,c_\mu,c_\tau)$. Appendix~\ref{app:kernel} proves that
\begin{equation}
 \operatorname{rank}\mathcal R_N=\begin{cases}1&N=2,3,\\2&N=4,5,7,\\3&N=6\text{ or }N\geq8.\end{cases}\label{rank}
\end{equation}
This rank counts independent local curvature data. The theory on the perturbative branch still has two gravitational polarizations. In particular, the nonzero response at $N=2$ gives no change in the vacuum equations. The number of independent spectral shifts is a separate question \cite{companion}.

\clearpage
\section{Background and master equations}\label{sec:master}
\subsection{Geometry at fixed mass}
In the Weyl representative at first EFT order, the metric in areal radius is
\begin{equation}
 \frac{\dd s^2}{M^2}=-A\,\dd t^2+B^{-1}\dd y^2+y^2\dd\Omega^2,\qquad
 B=f+\eps b,\quad A=f+\eps A_1,\quad A_1=b+2f\delta_1.
\label{eq:metricAB}\end{equation}
Primes denote $\dd/\dd y$ and dots denote $\partial_t$. For $u=y^{-3}$ and $f=1-2/y$, set
\begin{equation}
 \phi(y)=\frac{F_{0,u}}{96u},\qquad U(y)=\tfrac12 u F_{0,u}-F_0.\label{eq:phiU}
\end{equation}
The two independent background equations and the differential identity for $U$ are
\begin{align}
 b'&=-b/y-yU/2-8yu[f\phi''+(f'/2-f/y)\phi'],\label{bg1}\\*
 \delta_1'&=4yu\phi'',\qquad U'=48u^2\phi'.\label{bg2}
\end{align}
Only $F_0$ contributes at this order in the background equations (Sec.~\ref{sec:Fbackground}). Let $S_b$ denote the terms independent of $b$ in Eq.~\eqref{bg1}. Fixed ADM mass and unit lapse at infinity require $yb\to0$ and $\delta_1\to0$, giving
\begin{equation}
 b(y)=-\frac1y\int_y^\infty\!z S_b(z)\,\dd z,\qquad
 \delta_1(y)=-4\int_y^\infty\!\frac{\phi''(z)}{z^2}\,\dd z.\label{eq:intbg}
\end{equation}
For a term $F_0=c_0u^N$ one has $\phi=Nc_0u^{N-2}/96$, and the integrals give
\begin{align}
 b&=24(N-2)u\phi-\frac{8(N-2)}{N-1}\left(6N-7-\frac1N\right)\frac{u\phi}{y},\label{eq:bg_hom_b}\\*
 \delta_1&=-\frac{4(N-2)(3N-5)}{N-1}u\phi.\label{eq:bg_hom_delta}
\end{align}
Both shifts vanish at $N=2$. For an inhomogeneous polynomial the individual solutions add.

\subsection{Radial coordinate and normalization}\label{sec:canonical}
For radiative multipoles $\ell\geq2$ define
\begin{equation}
\begin{alignedat}{2}
 J_{\ell}&=\ell(\ell+1),&\qquad L_{\ell}&=J_{\ell}-2,\qquad n=L_{\ell}/2,\qquad d=ny+3,\\
 D&=f\partial_y,&\qquad \mathfrak g&=\sqrt{AB}=f+\eps(b+f\delta_1)+O(\eps^2).
\end{alignedat}
\label{eq:radialdefs}\end{equation}
The GR and corrected tortoise coordinates satisfy $\dd x_0/\dd y=f^{-1}$ and $\dd x/\dd y=\mathfrak g^{-1}$, so $D=\partial_{x_0}$ at fixed $t$. Use $-$ for odd parity and $+$ for even parity. The dimensionless GR potentials are
\begin{equation}
 V_{\pm,0}=fU_{\pm,0},\qquad U_{-,0}=\frac{J_{\ell}}{y^2}-\frac6{y^3},\qquad U_{+,0}=\frac{2[n^2(n+1)y^3+3n^2y^2+9ny+9]}{y^3d^2}.
 \label{eq:grpots}
\end{equation}
For time dependence $e^{-i\hat\omega t}$ the two canonical master fields obey
\begin{equation}
 \boxed{\frac{\dd^2\Psi_\pm}{\dd x^2}+(\hat\omega^2-\widehat V_\pm)\Psi_\pm=0},\label{master}
\end{equation}
where $\widehat V_\pm=M^2 V_\pm^{\rm phys}=V_{\pm,0}+\eps\Delta\widehat V_\pm+O(\eps^2)$. The canonical form uses the corrected $x$ and the field convention fixed in Sec.~\ref{sec:field}.

\clearpage
\subsection{Explicit potentials}\label{sec:canonical_potentials}
\begingroup
\setlength{\jot}{4.2pt}
\setlength{\abovedisplayskip}{8pt plus 1pt minus 1pt}
\setlength{\belowdisplayskip}{8pt plus 1pt minus 1pt}
\setlength{\abovedisplayshortskip}{5pt plus 1pt minus 1pt}
\setlength{\belowdisplayshortskip}{6pt plus 1pt minus 1pt}
The odd potential separates into a metric contribution, a direct $F_0$ term, and two terms independent of the background correction,
\begin{equation}
 \widehat V_-=\frac{L_{\ell} A}{y^2}+\frac{2AB}{y^2}-\frac{(AB)'}{2y} +\eps\left(\mathcal U_-[\phi]-\frac{fJ_{\ell}L_{\ell}}{8y^4}\mu+\mathcal T_-[\tau]\right),\label{odd}
\end{equation}
where
\begin{equation}
 \mathcal U_-[\phi]=-\frac{8f(y^2-10y+18)}{y^5}\phi'+\frac{8f(y^2-8y+13)}{y^4}\phi''-\frac{4f^2(y-4)}{y^2}\phi^{(3)}+f^3\phi^{(4)}.\label{oddphi}
\end{equation}
The magnetic response drops out of the even potential,
\begin{equation}
 \widehat V_+=\mathfrak g U_{+,0} +\eps f\left[C_b b+U_{+,0}\delta_1+C_U U+\sum_{k=1}^4 C_k\phi^{(k)}\right] +\eps\mathcal T_+[\tau].\label{even}
\end{equation}
The six rational coefficients are
\begin{align}
 C_b&=\frac{3[n^2(n+2)y^3-3n^2y^2-9ny-9]}{y^2d^3},\label{eq:pol_first}\\*
 C_U&=\frac{n^2(n+2)y^3-3n^2y^2-15ny-27}{2d^3},\\*
 C_1&=\frac{8}{y^5d^3}\left[\begin{aligned}
  &n^3(n^2+n+1)y^5+3n^2(3n^2+n+2)y^4\\*
  &{}+3n^2(12n-7)y^3+36n(3n-1)y^2 +9(17n-3)y+81
  \end{aligned}\right],\\*
 C_2&=-\frac4{y^4d^2}\big[2n^2y^4-15n^2y^3+(24n^2-30n)y^2 +(72n-27)y+72\big],\\*
 C_3&=\frac{4(y-2)(ny^2-4ny-6)}{y^3d},\qquad C_4=-f^2.\label{eq:pol_last}
\end{align}
The same differential expression gives the radiative correction in either sector. Define
\begin{equation}
 \sigma_-=-1,\quad\sigma_+=1,\qquad\rho_-=1/y,\quad\rho_+=n/d,\qquad z_\pm=f\rho_\pm-f'/2.
 \label{eq:radiative_defs}
\end{equation}
\begin{equation}
 w_\pm=\frac{\sigma_\pm\tau}{8f},\qquad
 a_{\tau,\pm}=\frac{\sigma_\pm}{8}(2\rho_\pm\tau-\tau'),\qquad
 k_\pm=2z_\pm a_{\tau,\pm}-\frac{\sigma_\pm}{4}\tau z_\pm'.
 \label{eq:radinput}
\end{equation}
In products with $D$, parentheses identify derivatives of coefficients, as in $D(a\Psi)=(Da)\Psi+aD\Psi$. The radiative contribution is
\begin{equation}
 \mathcal T_\pm[\tau]=-w_\pm V_{\pm,0}^2+(k_\pm-2(Da_{\tau,\pm}))V_{\pm,0}-a_{\tau,\pm}(DV_{\pm,0})-\tfrac12D^2 k_\pm+\tfrac12D^3 a_{\tau,\pm}.\label{tau}
\end{equation}
For evaluation near $y=2$, use $w_\pm V_{\pm,0}^2=\sigma_\pm f\tau U_{\pm,0}^2/8$. All quantities multiplying an explicit $\eps$ are evaluated on Schwarzschild. In particular $D=f\partial_y$ in Eq.~\eqref{tau}. Products of corrected metric functions in Eqs.~\eqref{odd} and \eqref{even} are expanded only to first order.
\par\endgroup

\clearpage
\subsection{Using the potentials and restoring the original metric}\label{sec:potential_application}
Given a contraction in the action, first form its Weyl part as in Sec.~\ref{sec:response_types} and compute the responses by Eqs.~\eqref{respF0}--\eqref{respMu} or directly by Eq.~\eqref{eq:probes}. Compute the metric with Eqs.~\eqref{eq:phiU}--\eqref{eq:bg_hom_delta} and insert it into Eqs.~\eqref{odd}--\eqref{tau}. For several independent couplings $\alpha_i$ of curvature degrees $N_i$, weight the metric and potential corrections for each unit interaction by $\alpha_i/M^{2N_i-2}$ and add the GR terms only once. Use the corrected $x$ and the boundary conditions of Eq.~\eqref{eq:qnmBC} for the QNM problem. From indexed Riemann contractions the Mathematica package \texttt{SchEFT}~\cite{SchEFT} returns both metrics and the master equations. The keys \texttt{WeylA}, \texttt{WeylB} give $A,B$ here, and \texttt{V-}, \texttt{V+} give $\widehat V_-,\widehat V_+$. The keys \texttt{A}, \texttt{B} give the original metric below. The potentials can be used in parametrized QNM calculations \cite{ParamRingdown,KimuraParam}.

If the original metric is needed, evaluate $\mathcal K^{\rm R}_{ab}$ of Eq.~\eqref{eq:Ricci_map} on Schwarzschild in the same dimensionless coordinates. For a static diagonal correction define $\kappa_{\rm R}=\mathcal K^{\rm R}_{\theta\theta}/(2y)$. The angular part of the redefined metric gives its areal radius $z=y+\eps\kappa_{\rm R}(y)$. Writing $A_{\rm R}=f(z)+\eps A_{{\rm R},1}(z)$ and $B_{\rm R}=f(z)+\eps B_{{\rm R},1}(z)$ gives
\begin{equation}
 A_{{\rm R},1}=A_1-\mathcal K^{\rm R}_{tt}-\kappa_{\rm R} f',\qquad
 B_{{\rm R},1}=b-f^2\mathcal K^{\rm R}_{yy}+2f\kappa_{\rm R}'-\kappa_{\rm R} f'.
\label{eq:arealmap}
\end{equation}
The right-hand sides are evaluated at $y=z$. The $2f\kappa_{\rm R}'$ term comes from $(\dd z/\dd y)^2$ in the inverse radial metric. This change of metric variables is distinct from the transformation of a master field in Sec.~\ref{sec:field}.

The first three terms of Eq.~\eqref{odd} coincide in areal gauge with the axial potential in Eq.~(4.10) of Ref.~\cite{FengPeng2024}, where the assumed fluid perturbation relation decouples axial stresses. Even for $\mu=\tau=0$ the curvature variation produces the additional term $\mathcal U_-[\phi]$. Conversely, interactions with $F_0=0$ can change the potentials at fixed geometry. This separation depends on the field convention. Different potentials alone do not establish a difference in QNM frequencies.

The multipole dependence makes the distinction explicit. At fixed $y>2$, $V_{\pm,0}=fJ_\ell/y^2+O(1)$ and $\rho_\pm$ remain bounded. In Eq.~\eqref{even} only $C_1=2J_\ell^2/y^3+O(J_\ell)$ contributes at quadratic order in $J_\ell$ outside $\mathcal T_+[\tau]$. Within $\mathcal T_\pm[\tau]$ only the first term of Eq.~\eqref{tau} contributes at that order. Hence
\begin{equation}
 \Delta\widehat V_-=\frac{fJ_\ell^2}{8y^4}\,(\tau-\mu)+O(J_\ell),\qquad
 \Delta\widehat V_+=\frac{fJ_\ell^2}{8y^4}\,(16y\phi'-\tau)+O(J_\ell).
\label{eq:leadingJ}
\end{equation}
For the cubic interaction of Sec.~\ref{sec:example_action}, $\mu=\tau=16y\phi'$ and both leading terms cancel. For the sextic example of Sec.~\ref{sec:sextic} they have opposite signs. Null geodesics of the static metric alone cannot account for this dependence. Equation~\eqref{eq:leadingJ} describes the coefficients of the EFT expansion in our field convention. Its use requires momenta below the cutoff and perturbatively small corrections.

\clearpage
\section{Reduction of the metric equations}\label{app:source}
\subsection{A conserved source on Schwarzschild}\label{sec:linearization}
Two expansions enter the calculation. Let $\lambda$ count the amplitude of the disturbance and write
\begin{equation}
 g=\bar g+\eps g_1+\lambda\big(h^{(0)}+\eps h^{(1)}\big)
          +O(\lambda^2,\eps^2).
 \label{eq:twoorders}
\end{equation}
Here $\bar g$ is Schwarzschild, with derivative $\bar\nabla$, and $g_1$ is the static correction. Denote the full curvature term in the field equations by $\mathcal H$, so $G+\eps\mathcal H=0$. The coefficients of $\eps$, $\lambda$ and $\lambda\eps$, respectively, give
\begin{align}
 \delta G_{\bar g}[g_1]+\overline{\mathcal H}&=0,\\*
 \delta G_{\bar g}[h^{(0)}]&=0,\label{eq:vacuum_linearization}\\*
 \delta G_{\bar g}[h^{(1)}]+\delta_{g_1}(\delta G[h^{(0)}])+\delta\mathcal H_{\bar g}[h^{(0)}]&=0 .
 \label{eq:branch_expansion}
\end{align}
For $h=h^{(0)}+\eps h^{(1)}$ the last two equations combine at fixed coordinate perturbation amplitudes into
\begin{equation}
 \delta G_{\bar g}[h]=\eps\mathscr T[h^{(0)}]+O(\eps^2),\qquad \mathscr T_{\alpha\beta}[h^{(0)}]=-\delta\mathcal H_{\bar g}[h^{(0)}]_{\alpha\beta}
   -\delta_{g_1}(\delta G[h^{(0)}])_{\alpha\beta}.
 \label{effsource}
\end{equation}
Here $\delta_{g_1}(\delta G[h])$ denotes the mixed second variation of the Einstein tensor, with no factor of $1/2$ because the two orderings cancel the Taylor factor. The first term in $\mathscr T$ is the direct curvature variation. The second is the change of the linearized Einstein operator on the corrected geometry. Only $F_0$ contributes to the latter, whereas all three responses can contribute to the former. The background derivative is taken at fixed coordinate perturbation amplitudes, by differentiating the general $A,B$ operator at $(f,f)$ along $(A_1,b)$. The explicit background-response source projection is given in Appendix~\ref{app:source_projection}.

Source conservation follows from the diffeomorphism identity. Set $E_{\alpha\beta}=G_{\alpha\beta}+\eps\mathcal H_{\alpha\beta}$ and vary $\nabla^\alpha E_{\alpha\beta}=0$ about the corrected solution. The variation of the divergence operator multiplies $E[g_{\rm bg}]=O(\eps^2)$, leaving $\nabla_{\rm bg}^{\alpha}\delta E_{\alpha\beta}=O(\eps^2)$. In the first-order expansion, the background variation of the divergence acting on $\delta G_{\bar g}[h^{(0)}]$ vanishes by Eq.~\eqref{eq:vacuum_linearization}. The Schwarzschild linearized Bianchi identity then implies
\begin{equation}
 \bar\nabla^\alpha\mathscr T_{\alpha\beta}[h^{(0)}]=0 .
 \label{eq:source_conserved}
\end{equation}
The background-derivative term in Eq.~\eqref{effsource} is generally required for conservation when $\overline{\mathcal H}\ne0$. Replacing $h$ by $h^{(0)}$ in the correction multiplied by $\eps$ changes the equations only at $O(\eps^2)$. Order reduction follows from this perturbative expansion \cite{ParkerSimon}. Extra modes of the full higher-derivative theory without a regular GR limit lie outside the expansion \cite{BuenoStability}.

\subsection{Harmonic projection and vacuum reconstruction}\label{sec:projection}
We use the sourced GR equations of Martel and Poisson~\cite{MP} with the Moncrief and Cunningham--Price--Moncrief variables~\cite{Moncrief,CPM,LenziDarboux,LenziReconstruction}. Rotational symmetry fixes $\ell$ and the azimuthal number, and parity invariance separates the two sectors. Equation~\eqref{effsource} requires only a vacuum reconstruction of $h^{(0)}$ to compute its right-hand side. Recovering $h^{(1)}$ from a solution requires the sourced reconstruction of Sec.~\ref{sec:inverse}.

In the $2+2$ decomposition of the spherically symmetric spacetime, the time--radial part of the Schwarzschild metric is $\bar g_{ab}=\operatorname{diag}(-f,f^{-1})$ in coordinates $(t,y)$. Indices $a,b$ refer to the time--radial part, $A,B$ to the unit sphere, and Greek indices to the full spacetime. In two-dimensional formulas $\bar\nabla_a$ denotes the covariant derivative of $\bar g_{ab}$. For $\ell\geq2$, choose the Regge--Wheeler gauge. Let $\mathcal Y$ be a real normalized scalar harmonic. With $\Omega_{AB}$ the unit-sphere metric, $\mathcal D_A$ its covariant derivative and $\varepsilon_{AB}$ its volume tensor ($\varepsilon_{\theta\varphi}=+\sin\theta$), define
\begin{equation*}
 \mathcal Y_A=\mathcal D_A\mathcal Y, \quad \mathcal Y_{AB}=\mathcal D_A\mathcal D_B\mathcal Y+(J_{\ell}/2)\Omega_{AB}\mathcal Y,\qquad
 \mathcal X_A=-\varepsilon_A{}^B\mathcal D_B\mathcal Y, \quad \mathcal X_{AB}=\mathcal D_{(A}\mathcal X_{B)}.
\end{equation*}
In even parity write $h_{ab}=H_{ab}\mathcal Y$. In static coordinates the independent amplitudes are
\begin{equation*}
 h_{tt}=fH_0\mathcal Y, \quad h_{ty}=H_1\mathcal Y, \quad h_{yy}=H_2\mathcal Y/f,\quad
 h_{AB}=y^2K\Omega_{AB}\mathcal Y, \quad h_{aA}=0.
\end{equation*}
The odd amplitudes are $h_{aA}=h_a \mathcal X_A$ with $h_{ab}=h_{AB}=0$. Spherical symmetry allows the use of an axisymmetric harmonic for each $\ell$.
With the potentials of Eq.~\eqref{eq:grpots}, the Schwarzschild wave operators are
\begin{equation}
 \mathcal L_\pm=-\partial_t^2+D^2-V_{\pm,0}.\label{eq:waveGR}
\end{equation}
\par\noindent\textit{Odd parity.}---Write $\mathscr T_{aA}=t_a\mathcal X_A$, $\mathscr T_{AB}=y^2t_{\rm o}\mathcal X_{AB}$ and $\mathscr P^a=2\bar g^{ab}t_b$. Conservation gives \mbox{$\bar\nabla_a\mathscr P^a+2y_a\mathscr P^a/y-L_{\ell} t_{\rm o}=0$}, since $\mathcal D^B\mathcal X_{AB}=-L_{\ell}\mathcal X_A/2$. Here $y_a=\partial_a y$. With $\varepsilon^{ty}=-1$, the Cunningham--Price--Moncrief master field defined on Schwarzschild is
\begin{equation}
 \Psi_{-,0}[h]=\frac{2y}{L_{\ell}}\varepsilon^{ab}\left(\bar\nabla_a h_b-\frac{2}{y}y_a h_b\right).\label{eq:odddef}
\end{equation}
The gauge-invariant odd amplitude reduces to $h_a$ in this gauge. The subscript $0$ in $\Psi_{\pm,0}[h]$ specifies the Schwarzschild metric used in the definition. Its argument $h$ can include both EFT orders. The odd source projection (Eq.~(5.16) of Ref.~\cite{MP}) is
\begin{equation}
 \mathcal L_-\Psi_{-,0}=\eps\frac{2y}{L_{\ell}}\left[\partial_t \mathscr P^y+D(f\mathscr P^t)\right].
 \label{eq:odd_projection}
\end{equation}
On the GR vacuum branch the metric reconstruction from $\Psi_{-,0}[h^{(0)}]$ is
\begin{equation}
 h_t=\tfrac12D(y\Psi_{-,0}),\qquad h_y=\frac{y}{2f}\partial_t\Psi_{-,0}.
 \label{eq:odd_reconstruction}
\end{equation}
\par\noindent\textit{Even parity.}---Use the source decomposition
\begin{equation}
\begin{alignedat}{3}
 \mathscr T_{ab}&=t_{ab}\mathcal Y,&\quad \mathscr T_{aA}&=t_a\mathcal Y_A,&\quad \mathscr T_{AB}&=y^2(t_L\Omega_{AB}\mathcal Y+t_T\mathcal Y_{AB}),\\
 \mathscr Q^{ab}&=\bar g^{ac}\bar g^{bd}t_{cd},&\quad \mathscr Q^a&=2\bar g^{ab}t_b,&\quad \mathscr Q^\flat&=2t_L,\quad \mathscr Q^\sharp=2y^2t_T,\quad \mathscr Q_{\rm tr}=\bar g_{ab}\mathscr Q^{ab}.
\end{alignedat}
\end{equation}
The calligraphic symbols distinguish the harmonic projections from the Weyl invariants of Eq.~\eqref{inv}. The even source conservation relations are
\begin{equation}
 \bar\nabla_b\mathscr Q^{ab}+\frac2y y_b\mathscr Q^{ab}-\frac{J_{\ell}}{2y^2}\mathscr Q^a-\frac{y^a}y\mathscr Q^\flat=0,\qquad \bar\nabla_a\mathscr Q^a+\frac2y y_a \mathscr Q^a+\mathscr Q^\flat-\frac{L_{\ell}}{2y^2}\mathscr Q^\sharp=0.\label{eq:evenconservation}
\end{equation}
Let $\Lambda=L_{\ell}+6/y=2d/y$. In Regge--Wheeler gauge the Schwarzschild even field is
\begin{equation}
 \Psi_{+,0}[h]=\frac{y}{n+1}\left[K+\frac{f}{n+3/y}(H_2-yK')\right].
\end{equation}
The source of the Zerilli equation follows from Eq.~(4.27) of Ref.~\cite{MP}, giving
\begin{equation}
\begin{aligned}
 \mathcal L_+\Psi_{+,0}&=\eps f\,\mathscr S_+[\mathscr T],\\
 \mathscr S_+[\mathscr T]&=\frac4\Lambda y_a\mathscr Q^a-\frac{\mathscr Q^\sharp}{y} +\frac{2}{J_{\ell}\Lambda}\left[\begin{aligned}
    &-2y^2y^a\bar\nabla_a \mathscr Q_{\rm tr}+\frac{24}{\Lambda}y_ay_b\mathscr Q^{ab}+2yf\mathscr Q^\flat\\
    &{}+\frac{y}{\Lambda}\left(L_{\ell}(L_{\ell}-2)+\frac{12(L_{\ell}-3)}{y}+\frac{84}{y^2}\right)\mathscr Q_{\rm tr}
   \end{aligned}\right].
\end{aligned}
\label{eq:even_projection}
\end{equation}
The vacuum reconstruction in the even sector, with $\Psi=\Psi_{+,0}[h^{(0)}]$, is
\begin{equation}
\begin{alignedat}{2}
 K&=D\Psi+\frac{n(n+1)y^2+3ny+6}{y^2d}\Psi,&\qquad H_2&=yK'+\frac{d}{yf}\left(\frac{n+1}{y}\Psi-K\right),\\
 H_0&=H_2,&\qquad H_1&=\frac y fD\dot\Psi+\frac{ny^2-3ny-3}{(y-2)d}\dot\Psi.
\end{alignedat}
\label{eq:even_reconstruction}
\end{equation}
In particular, the $H_0=H_2$ relation holds for the vacuum perturbation. The angular trace-free source changes this relation at first EFT order. The metric formulas above will be used only in terms already proportional to $\eps$.

\par\noindent\textit{Sources from the quadratic action.}---For the magnetic and radiative interactions the background variation vanishes, so the effective source is $\mathscr T=-\delta\mathcal H$. Let $S_{\rm int}^{(2)}$ stand for the corresponding quadratic action with the common prefactor $M^2/(16\pi G)$ and $\eps$ stripped off. Since the metric variation is taken with respect to the covariant perturbation, its variation is $\int\sqrt{-\bar g}\,\mathscr T^{\alpha\beta}\delta h_{\alpha\beta}\,\dd^4x$ in dimensionless units. Using $\int\mathcal Y^2\dd\Omega=1$ and $\int\mathcal X_A\mathcal X^A\dd\Omega=J_{\ell}$ gives, with $\delta$ here denoting an arbitrary variation of the perturbation amplitudes,
\begin{align}
 \delta S_{{\rm int},-}^{(2)}&=J_{\ell}\int\dd t\dd y\,(\mathscr P^t\delta h_t+\mathscr P^y\delta h_y),\label{eq:source_norm_odd}\\[2pt]
 \delta S_{{\rm int},+}^{(2)}&=\int\dd t\dd y\,y^2\left(f\mathscr Q^{tt}\delta H_0+2\mathscr Q^{ty}\delta H_1+\frac{\mathscr Q^{yy}}{f}\delta H_2+\mathscr Q^\flat\delta K\right).
 \label{eq:source_norm_even}
\end{align}
The factor of two from the symmetric mixed metric components is already included in these expressions. The omitted angular and vector equations follow from the conservation identities. Their sources generally remain nonzero.

\subsection{Order reduction of the projected source}\label{sec:radial_reduce}
Write $V_0=V_{\pm,0}$ and $\Psi_0=\Psi_{\pm,0}[h]$, suppressing the parity label. After Fourier transformation with $e^{-i\hat\omega t}$, all radial derivatives in the first-order source can be reduced using the GR equation $D^2\Psi=(V_0-\hat\omega^2)\Psi$, where $\Psi=\Psi_{\pm,0}[h^{(0)}]$ in this reduction. More explicitly, set $D^k\Psi\simeq p_k\Psi+q_kD\Psi$ with $(p_0,q_0)=(1,0)$, $(p_1,q_1)=(0,1)$. The recursion is
\begin{equation}
 p_{k+1}=Dp_k+(V_0-\hat\omega^2)q_k,\qquad q_{k+1}=p_k+Dq_k.
 \label{eq:recursion}
\end{equation}
Here $\simeq$ indicates that the GR wave equation is used within a first-order EFT correction. Repeated use of the GR wave equation therefore reduces the projected curvature source to
\begin{equation}
 (D^2+\hat\omega^2-V_0)\Psi_0=\eps(\mathscr A\Psi_0+\mathscr B D\Psi_0).
 \label{sourced}
\end{equation}
On the right-hand side one may use either $\Psi_{\pm,0}[h^{(0)}]$ or $\Psi_0$ to this order. Each coefficient is additive, $\mathscr A=\mathscr A^{(F_0)}+\mathscr A^{(\mu)}+\mathscr A^{(\tau)}$ and likewise for $\mathscr B$.

\subsection{Choice of canonical field}\label{sec:field}
To pass to the corrected tortoise coordinate, set $h_g=b/f+\delta_1$. Expanding $\partial_x=(1+\eps h_g)D$ gives $\partial_x^2=D^2+\eps[2h_gD^2+(Dh_g)D]+O(\eps^2)$. With the GR equation in the correction, Eq.~\eqref{sourced} becomes
\begin{equation}
 (\partial_x^2+\hat\omega^2-V_0)\Psi_0=\eps\big\{[\mathscr A+2h_g(V_0-\hat\omega^2)]\Psi_0+(\mathscr B+Dh_g)D\Psi_0\big\}.
\end{equation}
Substituting $\Psi_0=(1+\eps S_{\rm m})\chi$ with $D S_{\rm m}=(\mathscr B+Dh_g)/2$ (choose $S_{\rm m}(\infty)=0$ to fix the overall master normalization) gives
\begin{equation}
\begin{gathered}
 \partial_x^2\chi+[(1+\eps W_\omega)\hat\omega^2-V_0-\eps \Delta V_{\rm eff}]\chi=0,\\
 \Delta V_{\rm eff}-\hat\omega^2 W_\omega=\mathscr A+2h_g(V_0-\hat\omega^2)-\tfrac12 D(\mathscr B+Dh_g).
\end{gathered}
 \label{eq:normalise}
\end{equation}
For all three curvature responses, the correction on the right-hand side is at most quadratic in $\hat\omega$. Its frequency-independent part and coefficient of $-\hat\omega^2$ define $\Delta V_{\rm eff}$ and $W_\omega$, respectively. The normalization correction $S_{\rm m}$ may depend on $\hat\omega^2$. When $W_\omega=2Da_{\rm c}$ with a local radial function $a_{\rm c}$, we choose $a_{\rm c}(\infty)=0$ and remove the frequency dependence by the master-field transformation
\begin{equation}
 \chi=[1+\eps\big(a_{\rm c}D-\tfrac12(Da_{\rm c})\big)]\Psi_\pm.
\end{equation}
The commutator of $D^2+\hat\omega^2-V_0$ with $a_{\rm c}D-\tfrac12(Da_{\rm c})$ is $2(Da_{\rm c})D^2+a_{\rm c}(DV_0)-\tfrac12(D^3a_{\rm c})$. Using the zeroth-order equation in the first-order term cancels the explicit frequency dependence and gives
\begin{equation}
 \Delta V_{\rm can}=\Delta V_{\rm eff}-W_\omega V_0-a_{\rm c}(DV_0)+\tfrac12D^3a_{\rm c}.
 \label{eq:canon_reduction}
\end{equation}
Equivalently, the complete change of field on the exterior is
\begin{equation}
 \Psi_0=\left[1+\eps\left(a_{\rm c}D+S_{\rm m}-\tfrac12(Da_{\rm c})\right)\right]\Psi_\pm .
 \label{eq:combined}
\end{equation}
The inverse has the opposite first-order term. Adding a constant $c$ to $a_{\rm c}$ would add $-c(DV_0)$ to the potential shift, the effect of translating the tortoise origin. We fix this freedom at infinity. The transformation is internal to each parity and requires no Darboux relation between the sectors \cite{GlampedakisDarboux,LenziDarboux}. Its exterior derivation involves $b/f$, so the boundary problem requires a separate check in a regular chart (Sec.~\ref{sec:boundary}).

\section{Derivation of the potentials}\label{sec:derivation}
The $F_0$ term changes the background on which the Einstein operator acts. We therefore vary its covariant field equations. The terms proportional to $\mu$ and $\tau$ in Eq.~\eqref{rep} have vanishing first variations on Schwarzschild. Their sources follow directly from the quadratic action.

\Needspace{9\baselineskip}
\subsection{Background response and the static field equations}\label{sec:Fbackground}

Since $C_{abcd}C^{abcd}=8X=48q^2$, we write the first term in Eq.~\eqref{rep} as $F_0(q)\equiv\mathfrak F(C_{abcd}C^{abcd})$. The Gauss--Bonnet invariant gives a convenient form of this interaction. In four dimensions,
\begin{equation}
 C_{abcd}C^{abcd}=\mathcal G+\mathcal D_R,\qquad
 \mathcal D_R=2R_{ab}R^{ab}-\tfrac23 R^2=2G^{ab}(R_{ab}-g_{ab}R/6),
\end{equation}
where $\mathcal G=R_{abcd}R^{abcd}-4R_{ab}R^{ab}+R^2$. Expanding near the Ricci-flat background gives
\begin{equation}
 \mathfrak F(C_{abcd}C^{abcd})-\mathfrak F(\mathcal G)
 =\mathfrak F_{,\mathcal G}\mathcal D_R+O(\mathcal D_R^2)=G^{ab}\mathcal K_{ab}+O(\mathcal D_R^2).
 \label{eq:GBdiff}
\end{equation}
Since $\mathcal D_R^2$ starts at fourth order in the metric perturbation about Schwarzschild, it does not contribute to the background or quadratic action at first EFT order. The remaining difference is removed by the field redefinition of Sec.~\ref{sec:response_types},
\begin{equation}
 g^{\rm W}_{ab}=g^{\mathcal G}_{ab}+\eps\mathcal K_{ab}[g^{\mathcal G}],\qquad
 \mathcal K_{ab}=2\mathfrak F_{,\mathcal G}(R_{ab}-g_{ab}R/6).
 \label{eq:GBmap}
\end{equation}
This field redefinition changes neither the Ricci-flat background nor the leading-order vacuum perturbations, for which $\delta R_{ab}=0$. For a homogeneous term of degree $N\geq2$, $\mathfrak F_{,\mathcal G}|_0\propto u^{N-2}$ is regular at the horizon and bounded at infinity. Thus $\mathfrak F(\mathcal G)$ suffices for the background and order-reduced linear equations, although the two off-shell quadratic actions differ by a Ricci-perturbation square proportional to $\mathfrak F_{,\mathcal G}|_0[2\delta R_{ab}\delta R^{ab}-2(\delta R)^2/3]$. No extension of the representative through $C_{abcd}C^{abcd}=0$ is needed.

To express the field equations and their variations, we introduce two functions of the Gauss--Bonnet invariant before imposing the background equations,
\begin{equation}
 \phi(\mathcal G)=\mathfrak F_{,\mathcal G},\qquad U(\mathcal G)=\mathcal G\phi-\mathfrak F.\label{eq:bg_aux}
\end{equation}
The identity $\delta U=\mathcal G\,\delta\phi$ gives
$\delta(e\mathfrak F)=\phi\,\delta(e\mathcal G)-U\,\delta e$, where $e=\sqrt{-g}$. No independent scalar field or inversion of $\phi(\mathcal G)$ is required. On Schwarzschild $\overline{\mathcal G}=48u^2$, so these functions reduce to Eq.~\eqref{eq:phiU} and $U'=\overline{\mathcal G}\phi'$. In the following $\phi$ and $U$ denote these background values unless varied.
With the Lorentzian volume tensor $\varepsilon_{\alpha\beta\gamma\delta}$, define the double dual
\begin{equation}
 \mathsf P_{\alpha\beta\gamma\delta}=-\tfrac14\varepsilon_{\alpha\beta}{}^{\mu\nu}\varepsilon_{\gamma\delta}{}^{\rho\sigma}R_{\mu\nu\rho\sigma}.
\end{equation}
The minus sign makes $\mathsf P_{\alpha\beta\gamma\delta}=R_{\alpha\beta\gamma\delta}$ on a Ricci-flat metric. The correction to the Einstein equations is
\begin{equation}
 \mathcal H^{(F_0)}_{\alpha\beta}=\tfrac12g_{\alpha\beta}U+4\mathsf P_{\alpha\gamma\beta\delta}\nabla^\gamma\nabla^\delta\phi.
\end{equation}
Here the four-dimensional Gauss--Bonnet identity removes the undifferentiated $\phi$ contribution. Integrating the variation of the curvature twice by parts and using $\nabla^\alpha\mathsf P_{\alpha\gamma\beta\delta}=0$ leaves the Hessian term \cite{NojiriOdintsov}. For $\mathfrak F=c\mathcal G$ both terms vanish. For general $F_0$ the static components are
\begin{equation}
 \overline{\mathcal H}^{(F_0)t}{}_{t}=\frac U2+8u\left[f\phi''+\left(\frac{f'}2-\frac f y\right)\phi'\right],\qquad \overline{\mathcal H}^{(F_0)y}{}_{y}=\frac U2+8u\left(\frac{f'}2-\frac f y\right)\phi'.
\end{equation}
The first-order Einstein components are $G^t{}_t/\eps=(yb)'/y^2$ and $(G^y{}_y-G^t{}_t)/\eps=2f\delta_1'/y$. Equating these to the corresponding components of $-\overline{\mathcal H}$ yields Eqs.~\eqref{bg1} and \eqref{bg2}. The radial Bianchi identity then fixes the angular equation.

\setlength{\abovedisplayskip}{4.5pt plus 1.5pt minus 1.5pt}
\setlength{\belowdisplayskip}{4.5pt plus 1.5pt minus 1.5pt}
\Needspace{9\baselineskip}
\subsection{Linearized background response}\label{sec:scalar_source}
\noindent\textit{Covariant variation.}---In the $\mathfrak F(\mathcal G)$ representative put $\Phi_{\gamma\delta}=\bar\nabla_\gamma\bar\nabla_\delta\phi$. For the zeroth-order vacuum perturbation, $\delta R_{\alpha\beta}=0$, so the first variation of the double dual equals that of the Riemann tensor with all indices lowered. Varying the curvature correction to the field equations gives
\begin{equation}
\begin{aligned}
 \delta\mathcal H^{(F_0)}_{\alpha\beta}&=\tfrac12 U h_{\alpha\beta}
 +\tfrac12\bar g_{\alpha\beta}\overline{\mathcal G}\,\delta\phi +4\delta R_{\alpha\gamma\beta\delta}\bar\nabla^\gamma\bar\nabla^\delta\phi
 +4\bar R_{\alpha\gamma\beta\delta}\,\delta(\nabla^\gamma\nabla^\delta\phi),\\
 \delta(\nabla^\gamma\nabla^\delta\phi)&=\bar\nabla^\gamma\bar\nabla^\delta\delta\phi
 -h^{\gamma\mu}\bar g^{\delta\nu}\Phi_{\mu\nu}-h^{\delta\mu}\bar g^{\gamma\nu}\Phi_{\mu\nu} -\bar g^{\gamma\mu}\bar g^{\delta\nu}\delta\Gamma^\lambda_{\mu\nu}\partial_\lambda\phi.
\end{aligned}
\label{eq:deltaH}
\end{equation}
The standard curvature variations used here are given in Eq.~\eqref{eq:linear_curvature}.
For the background derivative in Eq.~\eqref{effsource}, evaluate the linearized curvature on the general static metric $g(A,B)$ before imposing Ricci flatness. At fixed $h_{\alpha\beta}$ the required operator is
\begin{equation}
 \delta_{g_1}(\delta G[h])=\left.\frac{\dd}{\dd\lambda_{\rm bg}}\delta G_{g(f+\lambda_{\rm bg}A_1,f+\lambda_{\rm bg}b)}[h]\right|_{\lambda_{\rm bg}=0}.
 \label{eq:bg_derivative}
\end{equation}
In particular, the covariant amplitudes $h_{tt}=fH_0\mathcal Y$ and $h_{yy}=H_2\mathcal Y/f$ stay fixed. Inserting $A$ and $B$ in these definitions while differentiating would spuriously vary $h$. Ricci terms in $\delta G$ must be kept until the derivative is taken.

In odd parity $\delta_-\mathcal G=0$. For the even-parity GR vacuum perturbation, the Gauss equation on the spherical two-surfaces gives their spacetime sectional-curvature perturbation $\delta W_{\rm sph}=(nK+fH_2-fyK')\mathcal Y/y^2$, with $\delta\mathcal G=48u\,\delta W_{\rm sph}$ on the Ricci-flat branch. This evaluation is consistent with the covariant variation
\begin{equation}
 \delta\mathcal G=2\bar R^{\alpha\beta\gamma\delta}\delta R_{\alpha\beta\gamma\delta}-4h^{\alpha\mu}\bar R_{\alpha\beta\gamma\delta}\bar R_\mu{}^{\beta\gamma\delta}.
\end{equation}
Inserting Eq.~\eqref{eq:even_reconstruction} gives
\begin{equation}
\begin{aligned}
 \delta\mathcal G&=\frac{48}{y^6}(\mathcal B_{\ell}\Psi-3D\Psi)\mathcal Y,\qquad \mathcal B_{\ell}=n(n+1)+\frac{9f}{yd},\\[1.5pt]
 \delta\phi&=\frac{\phi'}{(48/y^6)'}\,\delta\mathcal G=-\frac{y\phi'}6(\mathcal B_{\ell}\Psi-3D\Psi)\mathcal Y.
\end{aligned}
\label{eq:deltagb}
\end{equation}
The second derivative of $\mathfrak F$ with respect to $\mathcal G$ thus contributes to the even-parity source through $\delta\phi$. A parity-even scalar curvature invariant has no linear odd-parity perturbation on a spherical background.

\par\noindent\textit{From the projected source to the potential.}---Appendix~\ref{app:source_projection} gives the independent harmonic components and obtains the remaining ones from conservation. Applying Eqs.~\eqref{eq:odd_projection}, \eqref{eq:even_projection} and \eqref{eq:recursion} yields the coefficients in Appendix~\ref{app:radial_coefficients}. Here $\mathscr A_\pm^{(2)}$ and $\mathscr B_\pm^{(2)}$ denote the coefficients of $\hat\omega^2$ in $\mathscr A_\pm^{(F_0)}$ and $\mathscr B_\pm^{(F_0)}$, respectively. Equation~\eqref{eq:normalise} requires
\begin{equation}
 2Da_{\phi,\pm}=2h_g-\mathscr A^{(2)}_\pm+\tfrac12 D\mathscr B^{(2)}_\pm.
 \label{eq:freqtest}
\end{equation}
For odd parity Eq.~\eqref{eq:rawodd} gives $2Da_{\phi,-}=-4f\phi''$ and hence $a_{\phi,-}=-2\phi'$. Substitution in Eq.~\eqref{eq:canon_reduction} gives the metric terms in Eq.~\eqref{odd} and the explicit term~\eqref{oddphi}. For even parity a local solution vanishing at infinity is
\begin{equation}
\begin{aligned}
 a_{\phi,+}&=a_b b+\frac{y^4 U}{4(n+1)d} -\frac{2[5(n+1)y-6]}{3y(n+1)}\phi'+\frac{4(y-2)}{(n+1)d}\phi'',\\[1.8pt]
 a_b&=\frac{y^2[n(2n+1)y^2+(12n+9)y+6]}{2(n+1)(y-2)d^2}.
\end{aligned}
\label{eq:scalar_generator}
\end{equation}
To check the highest derivative in Eq.~\eqref{even}, write $a_{\phi,+}=a_b b+a_U U+a_1\phi'+a_2\phi''$ and use the coefficients of Appendix~\ref{app:radial_coefficients}, where index $6$ labels $\phi^{(4)}$. The fifth derivatives from $-D\mathscr B_+^{(F_0)}/2$ and $D^3a_{\phi,+}/2$ cancel since $\mathscr B_6^{(0)}=f^2a_2$. Collecting fourth derivatives gives
\begin{equation}
 f C_4=\mathscr A_6^{(0)}-\frac f2\big[\mathscr B_5^{(0)}+(\mathscr B_6^{(0)})'\big]
 +\frac{f^3}{2}\left(a_1+3a_2'-\frac{8f}{y^2}a_b\right)
 +\frac32 f^2f'a_2=-f^3 .\label{eq:fourth}
\end{equation}
The term proportional to $a_b$ comes from differentiating Eq.~\eqref{bg1} twice. Dropping the metric variation would miss this contribution. Eliminating $b',\delta_1',U'$ with Eqs.~\eqref{bg1} and \eqref{bg2} before collecting the lower derivatives gives Eqs.~\eqref{eq:pol_first}--\eqref{eq:pol_last}.

\setlength{\abovedisplayskip}{5.1pt plus 1.8pt minus 1.3pt}
\setlength{\belowdisplayskip}{5.1pt plus 1.8pt minus 1.3pt}
\subsection{Magnetic curvature response}\label{sec:magnetic_source}

Set $E_{\rm o}=h_t'-\dot h_y-2h_t/y$. In axisymmetric Regge--Wheeler gauge, $\delta R_{\theta\varphi ty}=E_{\rm o}\partial_\theta\mathcal X_\varphi/2$. Since $\partial_\theta\mathcal X_\varphi=-J_\ell\sin\theta\,\mathcal Y$, our orientation gives $v_I=-J_\ell E_{\rm o}\mathcal Y/(4y^2)$ and $\delta P=12u v_I$ [cf.~Eq.~(IV.11) of Ref.~\cite{ParityOdd}]. Angular integration gives
\begin{equation}
 S_{\mu,-}=\int\dd t\dd y\,\frac{\mu J_{\ell}^2}{16y^2}E_{\rm o}^2,\qquad S_{\mu,+}=0.
\end{equation}
With the normalization of Sec.~\ref{sec:projection}, set $c_{\mu,-}=\mu J_{\ell}/(16y^2)$. Equation~\eqref{eq:source_norm_odd} gives
\begin{equation}
 \mathscr P^t=-(2c_{\mu,-}E_{\rm o})'-\frac{4c_{\mu,-}E_{\rm o}}{y},\qquad
 \mathscr P^y=\partial_t(2c_{\mu,-}E_{\rm o}).
\end{equation}
For $\Psi=\Psi_{-,0}[h^{(0)}]$, Eq.~\eqref{eq:odddef} gives $E_{\rm o}=L_{\ell}\Psi/(2y)$. Put $m_\mu=J_{\ell}\mu/(8y^2)$, so that $2c_{\mu,-}E_{\rm o}=L_{\ell}m_\mu\Psi/(2y)$. Substituting in Eq.~\eqref{eq:odd_projection}, and reducing $D^2\Psi$ only in the correction, yields
\begin{align}
 \mathscr B_-^{(\mu)}&=-2Dm_\mu,\\*
 \mathscr A_-^{(\mu)}&=-D^2m_\mu-m_\mu[V_{-,0}+D(f/y)-(f/y)^2].
 \label{eq:magnetic_raw}
\end{align}
For this response $h_g=0$, $S_{\rm m}=-m_\mu$ and $W_\omega=0$. The normalization cancels $-D^2m_\mu$. Since $V_{-,0}+D(f/y)-(f/y)^2=f L_\ell/y^2$, the shifts are $\Delta\widehat V_-^{(\mu)}=-fJ_\ell L_\ell\mu/(8y^4)$ and $\Delta\widehat V_+^{(\mu)}=0$. The absence of $\mu'$ and $\mu''$ in the final answer results from this cancellation.

\subsection{Radiative curvature response}\label{sec:rad_action}
The quadratic radiative interaction $\tau\Ree(\delta\psi_0\delta\psi_4)$ couples the extreme Weyl perturbations. The explicit contractions are given in Appendix~\ref{app:radiative_sources}.
In odd parity define
\begin{equation}
 A_{\rm o}=\dot h_t/f+fh_y',\qquad B_{\rm o}=\dot h_y+h_t'-(f'/f)h_t.
\end{equation}
With the normalization of the magnetic sector, the two quadratic actions are
\begin{align}
 S_{\tau,-}&=\int\dd t\dd y\,\frac{\tau J_{\ell}L_{\ell}}{16y^2}(A_{\rm o}^2-B_{\rm o}^2),\\[2pt]
 S_{\tau,+}&=\int\dd t\dd y\,\frac{\tau J_{\ell}L_{\ell}}{64y^2}[(H_0+H_2)^2-4H_1^2].
\end{align}
The corresponding metric sources follow by variation according to Eqs.~\eqref{eq:source_norm_odd} and \eqref{eq:source_norm_even}. Their explicit expressions are given in Appendix~\ref{app:radiative_sources}. The even source has $\mathscr Q_{\rm tr}=\mathscr Q^\flat=0$.

\par\noindent\textit{Why the reduced variation works.}---The vacuum reconstruction uses the GR equations of motion. Substitution into an action therefore requires a check of its first variation. We construct a reduced functional using $z_\pm$ and $w_\pm$ of Eqs.~\eqref{eq:radiative_defs} and \eqref{eq:radinput}, vary the master field independently, and compare with the metric projection on a GR solution.
For the master normalization of Sec.~\ref{sec:projection}, the reduced quadratic Einstein--Hilbert action is, with the same overall prefactor $M^2/(16\pi G)$ suppressed,
\begin{equation}
 S_{\mathrm{GR},\pm}^{(2)}=\mathcal N_{\ell}\int\dd t\dd x_0\left[(\partial_t\Psi)^2-(D\Psi)^2-V_{\pm,0}\Psi^2\right],\qquad
 \mathcal N_{\ell}=\frac{J_{\ell}L_{\ell}}{8}.
 \label{eq:GRactionnorm}
\end{equation}
The normalization follows from the gauge-invariant GR reduction \cite{Moncrief,MP}. The asymptotic transverse trace-free strain is $\Psi\mathcal Y_{AB}/y$ or $\Psi\mathcal X_{AB}/y$ (up to the odd-harmonic sign). Inserting it into the GR kinetic term $\tfrac14(\partial_t h_{ij}^{\rm TT})^2$ and using the angular integral $J_{\ell}L_{\ell}/2$ gives $\mathcal N_{\ell}=J_{\ell}L_{\ell}/8$, in agreement with the gravitational-wave flux \cite{MP}.
Substituting the odd vacuum reconstruction into the curvature combinations gives
\begin{equation}
 A_{\rm o}=\frac y f(D+z_-)\partial_t\Psi,\qquad
 B_{\rm o}=\frac{y}{2f}(D^2+\partial_t^2+2z_-D)\Psi.
\end{equation}
The even vacuum reconstruction similarly gives
\begin{equation}
 H_1=\frac y f(D+z_+)\partial_t\Psi,\qquad
 H_0=H_2=\frac{y}{2f}(D^2+\partial_t^2+2z_+D)\Psi .
 \label{eq:actionrec}
\end{equation}
The last relation uses $D^2\Psi-\partial_t^2\Psi=V_{+,0}\Psi$. Inserting the reconstructions into the quadratic curvature corrections, with $\dd y=f\dd x_0$, gives the local quadratic functional
\begin{equation}
 S_{\tau,\pm}^{\rm red}=\mathcal N_{\ell}\int\dd t\dd x_0\,w_\pm\big[(D^2\Psi+\partial_t^2\Psi+2z_\pm D\Psi)^2-4(D\partial_t\Psi+z_\pm\partial_t\Psi)^2\big],\quad w_\pm=\frac{\sigma_\pm\tau}{8f}.
 \label{eq:reducedtau}
\end{equation}
The relative signs are inherited from the distinct null-curvature contractions in the metric actions, and $\mathcal N_{\ell} w_\pm=\sigma_\pm J_{\ell}L_{\ell}\tau/(64f)$ is the coefficient obtained directly from them.

To verify the reduced action in Eq.~\eqref{eq:reducedtau}, we compare its first variation, evaluated on GR solutions, with the metric source in the master equations, using Eqs.~\eqref{eq:source_norm_odd} and \eqref{eq:source_norm_even}. For odd parity, vary the vacuum reconstruction, convert to $x_0$ and integrate by parts to obtain
\begin{equation}
 \frac{\delta S_{\tau,-}^{\rm red}}{\delta\Psi}
 =-\frac{J_{\ell}y}{2}\big[\partial_t\mathscr P^y+D(f\mathscr P^t)\big]
 =-2\mathcal N_{\ell}\,\frac{2y}{L_{\ell}}\big[\partial_t\mathscr P^y+D(f\mathscr P^t)\big].
 \label{eq:odd_adjoint}
\end{equation}
Here the metric source is evaluated on the reconstructed GR solution. The even projection follows from integration by parts and source conservation (Appendix~\ref{app:radiative_adjoint}), giving
\begin{equation}
 \frac{\delta S_{\tau,+}^{\rm red}}{\delta\Psi}=-2\mathcal N_{\ell} f\left[\frac{4\mathscr Q^y}{\Lambda}-\frac{\mathscr Q^\sharp}{y}+\frac{48\mathscr Q^{yy}}{J_{\ell}\Lambda^2}\right].
 \label{eq:even_adjoint_match}
\end{equation}
Since $\delta S_{\mathrm{GR}}^{(2)}/\delta\Psi=2\mathcal N_{\ell}\mathcal L_\pm\Psi$, Eqs.~\eqref{eq:odd_adjoint} and \eqref{eq:even_adjoint_match} recover the first-order sourced equations from the reduced action on the GR-connected branch. The integrations by parts use compactly supported variations, without assuming that the QNM fields vanish at the boundaries.

\Needspace{10\baselineskip}
\par\noindent\textit{Reduction to a frequency-independent wave equation.}---Suppressing the parity index where unambiguous, integrate Eq.~\eqref{eq:reducedtau} by parts to obtain the integrand (divided by $\mathcal N_{\ell}$)
\begin{equation}
 w(D^2\Psi-\partial_t^2\Psi)^2+k(D\Psi)^2+\pi(\partial_t\Psi)^2,
\end{equation}
where the radial and time kinetic corrections are
\begin{align}
 k_\pm&=4w_\pm z_\pm^2-2D(w_\pm z_\pm)=2z_\pm a_{\tau,\pm}-\frac{\sigma_\pm}{4}\tau z_\pm',\label{eq:radiative_k}\\[1.2pt]
 \pi_\pm&=-2D^2w_\pm+6D(w_\pm z_\pm)-4w_\pm z_\pm^2.
 \label{eq:kpi}
\end{align}
Since $\rho_\pm'=-\rho_\pm^2$, the frequency coefficient is
\begin{equation}
 W_{\tau,\pm}=\pi_\pm+k_\pm=2Da_{\tau,\pm}=-\frac{\sigma_\pm f}{4}(\tau''-2\rho_\pm\tau'+2\rho_\pm^2\tau).
\end{equation}
It also follows by direct projection of the radiative metric sources using the reconstruction in Sec.~\ref{sec:projection} and the recursion \eqref{eq:recursion}. In terms of $\mathcal L_\pm$, the first square becomes
\begin{equation}
 w(\mathcal L_\pm\Psi)^2+2wV_0\Psi\mathcal L_\pm\Psi+wV_0^2\Psi^2 .
\end{equation}
Use the perturbative substitution $\Psi=\vartheta-\eps[w\mathcal L_\pm\vartheta/2+wV_0\vartheta]$ in the sum of the GR and radiative actions. The first variation of the GR action cancels the first two terms in this square to $O(\eps)$. The remaining action has time and radial kinetic coefficients $1+\eps\pi$ and $1-\eps k$, and potential coefficient $V_0-\eps wV_0^2$. With $\vartheta=(1+\eps k/2)\vartheta_c$, its radial kinetic coefficient becomes unity, while
\begin{equation}
 \Delta V_{\rm eff}=-w V_0^2+kV_0-\tfrac12D^2k,\qquad W_\omega=W_\tau .
 \label{eq:tau_action_shift}
\end{equation}
Inserting these expressions in Eq.~\eqref{eq:canon_reduction} yields Eq.~\eqref{tau}. The individual field substitutions contain $w\propto1/f$. Their combination on the perturbative branch is regular, as we now show.

\Needspace{11\baselineskip}
\section{Metric reconstruction and QNM boundary conditions}\label{sec:boundary}
The QNM problem selects an ingoing wave at the future horizon and an outgoing wave at infinity \cite{BertiReview}. Three fields enter the comparison. The projection $\Psi_{\pm,0}[h]$ uses Schwarzschild, the wave variable $\Psi_\pm$ satisfies Eq.~\eqref{master}, and the geometric field $Z_\pm$ defined below uses the corrected metric. The first is convenient in the exterior calculation. The other two allow a direct comparison at the physical boundaries.

\subsection{Horizon-fixed chart and geometric master fields}\label{sec:horizon_chart}
The corrected horizon is determined by $B(y_H)=0$, and $A/B=1+2\eps\delta_1+O(\eps^2)$ is finite and nonzero there. Since $f'(2)=1/2$,
\begin{equation}
 y_H=2-2\eps b(2)+O(\eps^2).
\end{equation}
Set $y=\varrho+\eps h_H(\varrho)$, where $h_H$ is analytic near $2$, $h_H(2)=-2b(2)$ and $h_H$ and its derivative decay at infinity. For example, $h_H=-2b(2)(2/\varrho)^3$ suffices. For sufficiently small $\eps$, this gives a smooth and invertible radial coordinate transformation throughout the exterior. Define $g_H(\varrho)=\mathfrak g/(\dd y/\dd\varrho)$. The nonextremal horizon is now at $\varrho=2$, and $g_H$ has a simple zero there through the retained~order. In the ingoing chart $v_{\rm in}=t+x$ the derivative at fixed $t$ is $\partial_x|_t=\partial_{v_{\rm in}}+g_H\partial_\varrho$. We expand at fixed $(v_{\rm in},\varrho)$. The fixed-$y$ exterior series is nonuniform at the shifted horizon.

\looseness=-1
Use the gauge-invariant amplitudes of Ref.~\cite{MP}, denoted by $\widetilde K$, $\widetilde h_{ab}$ and $\widetilde h_a$ in the respective sectors (they agree with the corresponding amplitudes in Regge--Wheeler gauge). The even geometric field is
\begin{equation}
 Z_+=\frac{y}{n+1}\left[\widetilde K+\frac{y^ay^b\widetilde h_{ab}-yy^a\nabla_a\widetilde K}{n+3/y}\right],\qquad y^a=\nabla^a y.\label{eq:geom_even}
\end{equation}
The odd geometric field is $Z_-=2y\varepsilon^{ab}(\nabla_a\widetilde h_b-2y_a\widetilde h_b/y)/L_{\ell}$, with the volume tensor of the corrected time--radial metric. For $Z_+$ the denominator is simply a regular normalization. The geometric numerator uses the corrected $y^a$. These fields are constructed from tensors, the area-radius gradient and the time--radial volume form, without dividing by the norm of the horizon Killing vector. They are regular for a regular metric perturbation in the ingoing chart.

\subsection{Regular master-field transformations}\label{app:boundary}
\looseness=-1
Combining Eq.~\eqref{eq:combined} with the change of the geometric definition eliminates the apparent poles. For example, the term $a_b b$ of Eq.~\eqref{eq:scalar_generator} combines with $-c_{Z,1}b$ from the change of the even field. Equation~\eqref{pole} gives $a_b-c_{Z,1}=3y^2/[2(n+1)d]$. Thus the even derivative coefficient due to $F_0$ becomes
\begin{equation*}
 a_{\rm reg}=\frac{3y^2b}{2(n+1)d}+\frac{y^4U}{4(n+1)d}-\frac{2[5(n+1)y-6]}{3y(n+1)}\phi'+\frac{4(y-2)}{(n+1)d}\phi''.
\end{equation*}
The multiplicative correction $\mathcal M$ to the even master field is local, regular and frequency independent, as shown by its explicit expression in Eq.~\eqref{Mclosed}. The radiative multiplier $s_{\tau,\pm}=k_\pm/2-w_\pm V_{\pm,0}$ is regular since $w_\pm V_{\pm,0}=\sigma_\pm\tau U_{\pm,0}/8$.
At first EFT order the background, magnetic and radiative field transformations add. The relation between the geometric and canonical fields is
\begin{equation}
\begin{alignedat}{2}
 Z_-&=[1+\eps(\mathsf a_-\partial_x+\mathsf b_-)]\Psi_-,&\quad Z_+&=[1+\eps(\mathsf a_+\partial_x+\mathsf b_+)]\Psi_+,\\[1.3pt]
 \mathsf a_-&=a_{\phi,-}+a_{\tau,-},&\quad \mathsf a_+&=a_{\rm reg}+a_{\tau,+},\\[1.3pt]
 \mathsf b_-&=(4/y-10/y^2)\phi'-f\phi''-\frac{J_{\ell}\mu}{8y^2}+s_{\tau,-}-\tfrac12(Da_{\tau,-}),&\quad
 \mathsf b_+&=\mathcal M+s_{\tau,+}-\tfrac12(Da_{\tau,+}).
\end{alignedat}
\label{regularfull}
\end{equation}
These local coefficients are finite at $y=2$, since $d=ny+3$ has no exterior zero for $\ell\geq2$. Only after cancellation do we replace $D$ by $\partial_x$ in the first-order terms. In the horizon-fixed ingoing chart the resulting maps are
\begin{equation}
 Z_\pm=\{1+\eps[\mathsf a_\pm(\partial_{v_{\rm in}}+g_H\partial_\varrho)+\mathsf b_\pm]\}\Psi_\pm+O(\eps^2),
\end{equation}
with smooth coefficients evaluated at $y(\varrho)$. The perturbative inverse is obtained by reversing the sign of the first-order correction. Both transformations preserve smooth ingoing master fields on the low-energy branch, without introducing negative powers of $\varrho-2$.

\subsection{From a canonical solution back to the metric}\label{sec:inverse}
The field map alone does not supply the components of the perturbed metric. To reconstruct them, expand $Z_\pm=Z_\pm^{(0)}+\eps Z_\pm^{(1)}$ using Eq.~\eqref{regularfull} in a common regular chart. At the horizon this is the chart of Sec.~\ref{sec:horizon_chart}. At infinity use $v_{\rm out}=t-x$. Work at fixed Fourier parameter, factoring out the corresponding time dependence before expanding radial amplitudes.

First reconstruct $h^{(0)}$ from $Z_\pm^{(0)}$ by the vacuum relations of Sec.~\ref{sec:projection}, expressed in regular coordinates as in Appendix~\ref{app:reconstruction}. This fixes the conserved source~\eqref{effsource}. Next differentiate the geometric definition of $Z_\pm$ at fixed $h^{(0)}$. The first-order Schwarzschild master function required by the sourced reconstruction is
\begin{equation}
 \psi_\pm^{(1)}\equiv\Psi_{\pm,0}[h^{(1)}]
 =Z_\pm^{(1)}-\big(\delta_{g_1} Z_\pm\big)[h^{(0)}].
 \label{eq:inverse_step}
\end{equation}
The derivative includes the variations of the areal radius and the time--radial tensors in the chart used for $g_1$. The subscript $0$ denotes the GR projection applied here to $h^{(1)}$. The projected field $\psi_\pm^{(1)}$ obeys the sourced GR equation with source $\mathscr T[h^{(0)}]$ and no overall $\eps$.

Finally, Eqs.~\eqref{eq:sourced_odd_rec} and \eqref{eq:even_rec_sourced} reconstruct $h^{(1)}$ with that source. In particular, the even trace is $-\mathscr Q^\sharp$. Appendix~\ref{app:reconstruction} shows that the remaining equations follow for a conserved source and that the metric is unique up to gauge for $\ell\geq2$. This construction uses only the leading vacuum solution and local first-order data. It also makes clear why using the vacuum inverse on the corrected canonical solution would generally give the wrong metric.

\subsection{Equivalence of quasinormal boundary conditions}\label{sec:qnm_branches}
\noindent\textit{Horizon boundary condition.}---In Eqs.~\eqref{odd} and \eqref{even}, the explicit curvature corrections vanish at $y=2$. The apparently singular weight $w_\pm=O(f^{-1})$ multiplies $V_{\pm,0}^2=O(f^2)$. The remaining terms in Eq.~\eqref{tau} contain $V_{\pm,0}$ or $D$ derivatives of the regular functions $k_\pm,a_{\tau,\pm},V_{\pm,0}$. Hence $\mathcal T_\pm[\tau]=O(f)$, as are the explicit magnetic and other curvature terms. The remaining metric terms give
\begin{equation*}
 \Delta\widehat V_-(2)=\frac{J_{\ell}-3}{4}b(2),\qquad
 \Delta\widehat V_+(2)=U_{+,0}(2)b(2).
\end{equation*}
Both equal $2b(2)V_{\pm,0}'(2)$. Expanding at $y_H$ therefore gives $\widehat V_\pm(y_H)=O(\eps^2)$. Since $g_H$ has a simple zero and all these coefficients are smooth on the horizon-fixed chart, the potentials take the form $g_H\mathcal U_H$ through first order, with $\mathcal U_H$ smooth at $\varrho=2$. Writing $\Psi=e^{-i\hat\omega x}p_H(\varrho)$ gives
\begin{equation}
 g_Hp_H''+(g_H'-2i\hat\omega)p_H'-\mathcal U_H p_H=0,
\end{equation}
where the derivatives in this equation are with respect to $\varrho$. The Frobenius indices are $0$ and $2i\hat\omega/g_H'(2)$.
For a mode proportional to $e^{-i\hat\omega t}$, the index-zero solution represents a perturbation proportional to $e^{-i\hat\omega v_{\rm in}}$ with a regular radial amplitude. The other index gives the outgoing local branch. We assume a noninteger index difference.
For the ingoing solution, the leading horizon amplitude of $Z_\pm$ equals that of $\Psi_\pm$ times
\begin{equation}
 1+\eps\big[\mathsf b_\pm(2)-i\hat\omega\mathsf a_\pm(2)\big].
 \label{eq:horizon_factor}
\end{equation}
The term $g_H\partial_\varrho p_H$ vanishes at the horizon. The factor is nonzero on the perturbative branch. The vacuum inverse is regular there, so $\mathscr T[h^{(0)}]$ and the subtraction in Eq.~\eqref{eq:inverse_step} are smooth in the same chart. The sourced inverse has no inverse power of $g_H$. Subject to its nondegeneracy condition, the metric therefore has a smooth ingoing amplitude. Conversely a smooth metric gives a smooth $Z_\pm$, and the inverse of Eq.~\eqref{regularfull} preserves that amplitude class.

\noindent\textit{Asymptotic boundary condition.}---For a homogeneous interaction of degree $N>2$, the metric corrections and the coefficients of the master-field transformations decay at infinity. At $N=2$ the map on the vacuum branch is the identity. In the outgoing chart $v_{\rm out}=t-x$, the reconstruction acts on the outgoing branch without introducing an ingoing phase. The higher-curvature source on the outgoing zeroth-order solution decays with additional inverse powers of radius in an asymptotically regular frame for $N>2$. Local differentiation and multiplication by the radial coefficients preserve the outgoing phase and its asymptotic expansion. The outgoing amplitude multiplier tends to unity since $\mathsf b_\pm+i\hat\omega\mathsf a_\pm\to0$. The radiative strain in a regular frame falls as $1/y$, although individual Regge--Wheeler gauge amplitudes may grow with radius.
For complex frequencies we select the outgoing solution first in the half-plane of exponential decay and continue it to the pole on the chosen sheet. This prescription excludes an ambiguity from radially subdominant waves at a damped QNM frequency.

\noindent\textit{Equivalence under metric redefinitions.}---The Ricci-removing map \eqref{eq:Ricci_map} and its inverse also preserve these branches. Its static part is smooth at the bifurcate Schwarzschild horizon. Stationarity and spherical symmetry permit a common regular horizon-fixed chart, restoring areal radius by a regular coordinate change if required. Its linearization differentiates regular ingoing data locally and tends to the identity on outgoing data at infinity. This extends the boundary correspondence to the original curvature action. Equality of the frequencies does not establish equality of the Green-function residues, which govern mode excitation \cite{LeaverResponse}. Prediction of waveforms requires transforming sources and observable strain as well \cite{SilvaExcitation}.

\par\noindent\textit{Scope of the equivalence.}---Consider an isolated low-energy mode at fixed $\ell\geq2$, away from zero frequency, cuts and Frobenius resonances. Where the even inverse with sign $\varsigma$ is used, require $(n+1)/y+\varsigma i\hat\omega\ne0$. This holds for $\Ree\hat\omega\ne0$ on the real exterior. Check it separately on complex contours. A zero requires another inverse but need not be a physical singularity. Then Eq.~\eqref{master} has boundary conditions
\begin{equation}
 \Psi_\pm\sim\begin{cases}
 e^{-i\hat\omega x},& x\to-\infty,\\
 e^{+i\hat\omega x},& x\to+\infty.
 \end{cases}\label{eq:qnmBC}
\end{equation}
The implication for the spectrum can be seen at any fixed exterior matching point. Let \mbox{$W_x[p,q]=p\,\partial_x q-q\,\partial_x p$} and apply Eq.~\eqref{regularfull} to the horizon and infinity solutions at the same frequency. Using the leading wave equation in the first-order term gives
\begin{equation}
 W_x[Z_H,Z_\infty]
 =\big[1+\eps(2\mathsf b_\pm+D\mathsf a_\pm)\big]W_x[\Psi_H,\Psi_\infty]+O(\eps^2).
 \label{eq:wronskian}
\end{equation}
This factor is the determinant of the map on the field and its first derivative. Boundary normalizations contribute only nonzero factors. Thus a simple zero in each parity sector has the same first-order shift in either description. With parity mixing one projects onto the degenerate pair [Sec.~VI A of Ref.~\cite{ParityOdd}]. We exclude defective zeros.

\Needspace{8\baselineskip}
\section{Applications and checks}\label{sec:worked}
The cubic example tests all three responses and both kinds of field transformation. A sextic example then isolates the radiative response. We finish with limits that can be compared directly with earlier calculations.

\subsection{A cubic Riemann contraction}\label{sec:example_action}
Consider the cubic interaction of Ref.~\cite{deRham}, with the Einstein--Hilbert prefactor understood,
\begin{equation}
 L_{\rm R}=R+\alpha R_{ab}{}^{cd}R_{cd}{}^{ef}R_{ef}{}^{ab},\qquad \eps=\alpha/M^4.\label{ex:action}
\end{equation}
The published equations use a different metric representative and retain a frequency-dependent potential. The comparison thus tests the field transformations as well as the curvature responses.

\textit{Curvature responses.}---In Eq.~(2.3) of Ref.~\cite{deRham} (arXiv v3), take only $d_9\ne0$ and set $r_g=2M$. With $M_\star$ denoting the heavy mass scale called $M$ there, $\alpha=2d_9/(M_\star^2M_{\rm Pl}^2)$, or $\epsilon_{\rm lit}d_9=\eps/32$. Here the overall coupling is included in $\eps$, so the response functions below are for unit coefficient. After removing Ricci-dependent terms, the cubic interaction is represented by the pure Weyl contraction $C_{ab}{}^{cd}C_{cd}{}^{ef}C_{ef}{}^{ab}=-16\Ree\mathsf J$, so that $F=-16Y$ in our dimensionless conventions. Equations~\eqref{respF0}--\eqref{respMu} and \eqref{eq:phiU} give
\begin{equation}
 F_0=96u^3,\qquad \mu=\tau=-144u,\qquad \phi=3u,\qquad U=48u^3.\label{ex:responses}
\end{equation}
\textit{Background geometry.}---In the Weyl representative, the fixed-mass solution of Eqs.~\eqref{bg1} and \eqref{bg2} has $\delta_1=-24/y^6$ and
\begin{equation}
 A_{\rm W}=f+\eps\frac{24y-32}{y^7},\qquad B_{\rm W}=f+\eps\frac{72y-128}{y^7}.\label{ex:bgC}
\end{equation}
\textit{Canonical potentials.}---\label{sec:example_potentials}With $\mathfrak g_{\rm W}=\sqrt{A_{\rm W}B_{\rm W}}=f+\eps(48/y^6-80/y^7)$, substitution into Eqs.~\eqref{odd}--\eqref{tau} gives
\begin{equation}
 \widehat V^{\rm W}_\pm=\mathfrak g_{\rm W} U_{\pm,0}+\eps f U^{\rm W}_{\pm,1}(y)+O(\eps^2).\label{ex:Vc}
\end{equation}
The two residuals are
\begin{equation}
 U^{\rm W}_{-,1}=\frac{24}{y^9}\left[45(J_{\ell}-6)y^2+(1362-106J_{\ell})y-1650\right],\label{ex:oddC}
\end{equation}
\begin{equation}
 \medmuskip=3mu
\begin{aligned}
 U^{\rm W}_{+,1}=\frac{48}{y^9d^3}\bigl[&-45n^3(n-2)y^5+n^2(104n^2-901n+621)y^4+3n(533n^2-1653n+495)y^3\\
  &{}+9(901n^2-1218n+135)y^2+3(5765n-2889)y+13437\bigr].
\end{aligned}
\label{ex:evenC}
\end{equation}
The highest power in each numerator vanishes for $\ell=2$ ($J_\ell=6$, $n=2$). Both residuals are defined relative to $\mathfrak g_{\rm W} U_{\pm,0}$, so comparison with a different convention requires transforming the leading term as well.

\Needspace{10\baselineskip}
\textit{Comparison with the published equations.}---\label{sec:example_matching}In the original Riemann frame, $z=r_{\rm R}/M$ and Eqs.~(2.7)--(2.10) of Ref.~\cite{deRham} give
\begin{equation}
 A_{\rm R}=f(z)+\eps\frac{40}{z^7},\qquad B_{\rm R}=f(z)+\eps\frac{216z-392}{z^7}.\label{ex:bgR}
\end{equation}
The single-Ricci term in the cubic Riemann invariant is $RC_{abcd}C^{abcd}/2$, modulo terms quadratic in the Ricci tensor. Equation~\eqref{eq:Ricci_map} then gives the background field redefinition and areal-radius change
\begin{equation}
 g^{\rm W}_{ab}=\left(1+\frac{24\eps}{z^6}\right)g^{\rm R}_{ab}+O(\eps^2),\qquad y=z+\frac{12\eps}{z^5}+O(\eps^2).\label{ex:metricmap}
\end{equation}
For instance $\mathcal K^{\rm R}_{ab}=-24\bar g_{ab}/y^6$ gives $\kappa_{\rm R}=-12/y^5$. Substitution into Eq.~\eqref{eq:arealmap} takes Eq.~\eqref{ex:bgC} to Eq.~\eqref{ex:bgR}. The ADM mass and time normalization are unchanged and $\dd x_{\rm W}=\dd x_{\rm R}$ at this order.

In Eq.~(2.23) of Ref.~\cite{deRham} the frequency coefficient is $c_s^{-2}=1+\eps W_{\rm R}$, with $W_{\rm R}=288f(z)/z^5$ from their Eq.~(2.24). The published potential is $\mathfrak g_{\rm R} U_{\pm,0}(z)+\eps f(z)U^{\rm R}_{\pm,1}(z)$ in our conventions, where $\mathfrak g_{\rm R}=\sqrt{A_{\rm R}B_{\rm R}}$. To obtain $U^{\rm R}_{\pm,1}$, take the $d_9$ terms in their Eqs.~(B.6) and (B.7), multiply the residuals by $M^2$, set $s=r_{\rm R}/r_g=z/2$ and use $\epsilon_{\rm lit}d_9=\eps/32$. The additional factor $f$ is already displayed in the potential above. The first-order coefficient is then $\Delta V^{\rm R}_\pm=(108/z^6-176/z^7)U_{\pm,0}+fU^{\rm R}_{\pm,1}$.

The transformation coefficient $a_{\rm R}=-36/z^4$ satisfies $2D_z a_{\rm R}=W_{\rm R}$, with $D_z=f(z)\partial_z$, so Eq.~\eqref{eq:canon_reduction} removes the explicit frequency dependence. Expanding also the radial map in Eq.~\eqref{ex:metricmap}, and evaluating the first-order terms at $z=y$, gives the matching identity
\begin{equation}
 \left(\frac{48}{y^6}-\frac{80}{y^7}\right)U_{\pm,0}+fU^{\rm W}_{\pm,1}
 =\Delta V^{\rm R}_\pm-W_{\rm R} V_{\pm,0}-a_{\rm R}(DV_{\pm,0})+\frac12D^3a_{\rm R}-\frac{12}{y^5}V'_{\pm,0}.\label{ex:match}
\end{equation}
The universal potentials and the published equations agree for both parities at arbitrary exterior radius and multipole. Equation~\eqref{ex:match} is an identity between rational functions of $y,n$. The transformations are regular at the shifted horizon and approach the identity at infinity, preserving the generic QNM boundary conditions of Sec.~\ref{sec:boundary}.

\subsection{A radiative interaction at fixed geometry}\label{sec:sextic}
Consider the real part of the Weyl discriminant with unit coefficient,
\begin{equation}
 F=\Ree(\mathsf I^3-6\mathsf J^2)=X^3-3XP^2-6Y^2+6Q^2 .
 \label{eq:sextex}
\end{equation}
On Schwarzschild $F_0=0$, while $F_Y=-12Y$, $F_{PP}=-6X$ and $F_{QQ}=12$. Equation~\eqref{respMu} gives $\mu=(648-2592+1944)u^4=0$. This leaves
\begin{equation}
 \tau=648y^{-12},\qquad A=B=f,\qquad
 \Delta\widehat V_\pm=\mathcal T_\pm[648y^{-12}].
\end{equation}
The leading multipole dependence in Eq.~\eqref{eq:leadingJ} is therefore
\begin{equation}
 \Delta\widehat V_\pm=-81\sigma_\pm f\,J_\ell^2/y^{16}+O(J_\ell).
\end{equation}
At the same curvature degree, $K_6$ in Appendix~\ref{app:kernel} has all three responses zero. These two sextic polynomials agree on the entire spherical background and differ already in their quadratic actions.

\Needspace{10\baselineskip}
\subsection{Other consistency checks}\label{sec:example_other}\label{sec:example_quadratic}
\textit{Quadratic curvature.}---For $F=8cX$, the vacuum Weyl representative of a general parity-invariant quadratic interaction, $F_0=48cu^2$ and $\mu=\tau=0$. Thus $\phi=c$, $U=b=\delta_1=0$ and Eqs.~\eqref{odd}--\eqref{tau} recover both GR potentials, in agreement with the massless sector of quadratic gravity~\cite{AntoniouQNM2025}. The extra massive modes of the full theory~\cite{AntoniouQNM2025,AntoniouSuppression2026} are outside the perturbative EFT branch.

\textit{Quartic curvature.}---For $F=X^2$, $F_0=36u^4$, $\mu=\tau=0$, and the background equations give $\phi=3u^2/2$, $U=36u^4$, $b=72/y^9-134/y^{10}$ and $\delta_1=-28/y^9$. For $F=P^2$, only $\mu=144u^2$ is nonzero. Since $C_{abcd}C^{abcd}=8X$ and $(C_{abcd}({}^*C)^{abcd})^2=64P^2$ with the standard Hodge dual, the negative interaction sign and dual without $1/2$ in Ref.~\cite{Cardoso} (arXiv v3) require $\epsilon_1=-\eps/64$ and $\epsilon_2=-\eps/256$, respectively. The $X^2$ background agrees with their Eqs.~(5) and (6). Their Eqs.~(A1), (A3) and (A5) give $W=-252f/y^8$ in our normalization, removed by $a_{\rm c}=18/y^7$. With $U_{\pm,1}^{\rm lit,0}$ the frequency-independent published residuals multiplied by $M^2$ before converting $\epsilon_1$, the residuals from Eqs.~\eqref{odd} and \eqref{even} satisfy
\begin{equation*}
 f U_{\pm,1}^{(X^2)}=-\frac{f}{64}U_{\pm,1}^{\rm lit,0}-W V_{\pm,0}-a_{\rm c}(DV_{\pm,0})+\tfrac12D^3 a_{\rm c},
\end{equation*}
where $\widehat V_\pm^{(X^2)}=\mathfrak g U_{\pm,0}+\eps f U_{\pm,1}^{(X^2)}$. The metric factor is the same in the two frames to this order.

The $P^2$ correction, $\Delta\widehat V_-=-18fJ_{\ell}L_{\ell}/y^{10}$ and $\Delta\widehat V_+=0$, agrees with their Eqs.~(A9) and (A10). The homogeneous background also reproduces their Eqs.~(C4) and (C5) for powers of $R_{abcd}R^{abcd}$, with our curvature degree $N$ equal to twice their exponent.

\textit{Magnetic interactions of arbitrarily high degree.}---For the family of even curvature degree $N=2k+4$ in Ref.~\cite{Nakashi}, let $\mathcal C=R_{abcd}R^{abcd}$ and define $\widetilde{\mathcal C}$ using the dual without $1/2$, so that $\widetilde{\mathcal C}^{\,2}=256P^2$ in the Weyl representative. The operator $F=-(\mathcal C/12)^k\widetilde{\mathcal C}^{\,2}$ at $M=1$ has $F_0=\tau=0$ and $\mu=-36864\,4^k y^{-6k-6}$. The predicted shift is
\begin{equation}
 \Delta\widehat V_-=4608\,4^k f J_\ell L_\ell\, y^{-6k-10},
 \qquad \Delta\widehat V_+=0 .
\end{equation}
Writing the heavy scale of Ref.~\cite{Nakashi} as $\Lambda_{\rm EFT}$, our overall coefficient is $\eps=(M\Lambda_{\rm EFT})^{-4k-6}$. With $r_H=2M$ this gives their Eqs.~(19)--(21), including the sign. Table~\ref{tab:workedchecks} summarizes the checks.
\begin{table}[!htbp]
\centering\small
\renewcommand{\baselinestretch}{1.10}\selectfont
\renewcommand{\arraystretch}{1.18}
\caption{Comparison of the universal master equations with known results. Couplings are matched to the action and curvature conventions of each reference.}\label{tab:workedchecks}
\smallskip
\setlength{\tabcolsep}{6pt}
\begin{tabular}{@{}p{.255\linewidth}p{.321\linewidth}p{.351\linewidth}@{}}
\toprule
Interaction & Response or limit & Reference result \\
\midrule
$C_{abcd}C^{abcd}$ & {\raggedright Gauss--Bonnet equivalence in vacuum EFT\par} & {\raggedright GR in both parities (Sec.~\ref{sec:example_quadratic})\par} \\
$C_{ab}{}^{cd}C_{cd}{}^{ef}C_{ef}{}^{ab}$ & {\raggedright All three responses and field frame\par} & {\raggedright Cubic odd and even equations~\cite{deRham}\par} \\
$(C_{abcd}C^{abcd})^2$ & {\raggedright Background response\par} & {\raggedright Quartic odd and even equations~\cite{Cardoso}\par} \\
$(C_{abcd}{}^*C^{abcd})^2$ & {\raggedright Pure magnetic response\par} & {\raggedright Only odd parity changes~\cite{Cardoso}\par} \\
$-(\mathcal C/12)^k\widetilde{\mathcal C}^{\,2}$ & {\raggedright Magnetic family, $k\geq0$\par} & {\raggedright Odd correction for all $k$~\cite{Nakashi}\par} \\
\bottomrule
\end{tabular}
\end{table}
\FloatBarrier

\Needspace{10\baselineskip}
\section{Conclusions}\label{sec:conclusions}
A single algebraic expansion of a Weyl polynomial on Schwarzschild determines the two master equations for every radiative multipole. The value along the purely electric family fixes the metric. Two further quadratic coefficients measure radial magnetic curvature and the splitting of the angular Weyl eigenvalues. Their different parity content explains why spherical background data cannot in general predict the ringdown dynamics.

These equations give a consistency test for parametrized perturbations in the convention of Sec.~\ref{sec:master}. Once $F_0$ is fixed, the remaining even correction must be generated by one function $\tau$ common to all multipoles. Subtracting the $F_0$ and $\tau$ contributions from the odd correction must leave $-fJ_\ell L_\ell\mu/(8y^4)$ with a single $\mu(y)$. Equation~\eqref{rank} further restricts the available coefficients at each degree. These are necessary conditions for a common covariant origin. They apply after matching the metric, radial coordinate, and master variables.

The derivation gives a regular route back to metric perturbations for ordinary modes satisfying the conditions of Sec.~\ref{sec:qnm_branches}. Equality of QNM frequencies under these changes of variables is compatible with different potential functions. A distinct degeneracy arises when two interactions already have the same local quadratic expansion, as classified in Appendix~\ref{app:kernel}. The companion Letter~\cite{companion} considers what the spectrum can distinguish. Extending the present construction to rotation would require treating a complex background Weyl eigenvalue with both radial and angular dependence. Independent derivatives of curvature and nonlinear perturbations also lie outside the present classification.

\Needspace{8\baselineskip}
\begin{acknowledgments}
J. P. is supported by the National Natural Science Foundation of China under Grant No.~12405049. X.-H. F. is supported by the National Natural Science Foundation of China under Grants No.~11905157 and No.~11935009 and by the Tianjin University Self-Innovation Fund Extreme Basic Research Project under Grant No.~2025XJ21-0007.
\end{acknowledgments}

\FloatBarrier
\appendix
\section{Rank and kernel of the response map}\label{app:kernel}
\subsection{Rank at fixed curvature degree}\label{app:response_rank}
Assign weights $2,3,2,3$ to $X,Y,P,Q$, respectively. For $N=6$ and every $N\geq8$ choose three polynomials of weight $N$ of the form
\begin{equation}
 X^aY^b,\qquad X^cY^dP^2,\qquad X^eY^h\Ree(\mathsf I^3-6\mathsf J^2).
\end{equation}
The required nonnegative exponents exist because each of $N$, $N-4$ and $N-6$ is either zero or at least two, hence a sum of twos and threes. Only the first has a nonzero $F_0$. The second has a pure magnetic response and the third a pure radiative response by Eq.~\eqref{eq:sextex}. The response matrix is triangular with nonzero diagonal.

At $N=2,3$ the respective bases consist of $X$ and $Y$. At $N=4,5$ the bases are $\{X^2,P^2\}$ and $\{XY,PQ\}$. In each pair the second element has a nonzero purely magnetic response. At $N=7$ the basis is $\{X^2Y,YP^2,XPQ\}$. The last two responses satisfy $\mathcal R_7(2XPQ-3YP^2)=0$ and span one magnetic direction. These cases exhaust the degrees and prove Eq.~\eqref{rank}.

\subsection{Operators with vanishing quadratic response}\label{app:invisible_operators}
Let $\mathcal R:F\mapsto(F_0,\mu,\tau)$ denote the response map on $\RR[X,Y,P,Q]^+$, the subring invariant under $(P,Q)\mapsto(-P,-Q)$. Its kernel is an ideal. If a polynomial and its first two curvature variations vanish on Schwarzschild, so do those of its product with any polynomial in this subring.
\begin{proposition}[Kernel ideal]\label{prop:kernel}
The kernel of the algebraic response map in $\RR[X,Y,P,Q]^+$ is generated by
\begin{alignat}{2}
 K_6&=8Q^2-3XP^2,&\qquad K_7&=2XPQ-3YP^2,\\*
 K_{8a}&=4YPQ-X^2P^2,&\qquad K_{8b}&=P^4,\\*
 K_9&=P^3Q,&\qquad K_{12}&=(X^3-6Y^2)^2.\label{gens}
\end{alignat}
\end{proposition}

\begin{proof}[Proof of Proposition~\ref{prop:kernel}]
\renewcommand{\qedsymbol}{}
Set $\Delta=X^3-6Y^2$ and write
\begin{equation}
 F=\mathfrak A+\mathfrak B P^2+\mathfrak C PQ+\mathfrak D Q^2+O((P,Q)^4),
 \qquad \mathfrak A,\mathfrak B,\mathfrak C,\mathfrak D\in\RR[X,Y].
\end{equation}
Reduction modulo $\Delta$ leaves a polynomial in $X$ plus $Y$ times a polynomial in $X$. At $(X,Y)=(6u^2,-6u^3)$ these parts contain disjoint even and odd powers of $u$. Thus the evaluation kernel is $(\Delta)$ and its image is $\RR[u^2,u^3]$. Vanishing $F_0$ requires $\mathfrak A=\Delta\mathfrak A_1$. Since $\partial_Y\Delta=-12Y$ is nonzero along the nonflat family, vanishing $\tau$ requires $\mathfrak A_1$ to vanish there as well. Hence $\mathfrak A$ is a multiple of $K_{12}$.

Modulo $K_6$ we can replace $Q^2$ by $3XP^2/8$. For $\widetilde{\mathfrak B}=\mathfrak B+3X\mathfrak D/8$ the last condition $\mu=0$ reads
$\widetilde{\mathfrak B}=(3u/2)\mathfrak C$ in the image ring. The right-hand side belongs to this ring only if $\mathfrak C$ has zero constant term. Write $\mathfrak C=X\mathfrak C_1+Y\mathfrak C_2$ modulo $\Delta$. Using $uX=-Y$ and $uY=-X^2/6$ reduces the magnetic part to $\mathfrak C_1 K_7/2+\mathfrak C_2 K_{8a}/4$ modulo $\Delta P^2$ and $\Delta PQ$. Both remainders lie in the same ideal since
\begin{equation}
 2YK_7-XK_{8a}=\Delta P^2,\qquad X^2 K_7-3YK_{8a}=2\Delta PQ .
\end{equation}
The same $Q^2$ reduction turns every monomial of even magnetic degree at least four into a multiple of $P^4$ or $P^3Q$. Conversely, Eqs.~\eqref{respF0}--\eqref{respMu} annihilate all six generators, which proves the claim.
\end{proof}

Nonzero Weyl polynomials with vanishing quadratic response first occur at degree six. Taking $v=i\lambda_{\rm t}p$, $s_1=\lambda_{\rm t}(q_1+iq_2)$ and $s_2=\xi_1=\xi_2=0$ gives $K_6=-5184u^3p q_1 q_2\lambda_{\rm t}^3+O(\lambda_{\rm t}^4)$. Hence it is not a curvature identity. This algebraic test alone does not prove nonredundancy modulo EFT field redefinitions and boundary terms. The on-shell scattering test and its spectral implications are addressed separately in Ref.~\cite{companion}.

\section{Harmonic projection of the background response}\label{app:rawsource}
\subsection{Covariant variation and harmonic projection}\label{app:source_projection}
The curvature variation is computed from
\begin{equation}
\begin{aligned}
 \delta\Gamma^\alpha_{\beta\gamma}&=\tfrac12\bar g^{\alpha\delta}(\bar\nabla_\beta h_{\delta\gamma}+\bar\nabla_\gamma h_{\delta\beta}-\bar\nabla_\delta h_{\beta\gamma}),\\
 \delta R^\alpha{}_{\beta\gamma\delta}&=\bar\nabla_\gamma\delta\Gamma^\alpha_{\delta\beta}-\bar\nabla_\delta\delta\Gamma^\alpha_{\gamma\beta},\quad \delta R_{\alpha\beta\gamma\delta}=\bar g_{\alpha\mu}\delta R^\mu{}_{\beta\gamma\delta}+h_{\alpha\mu}\bar R^\mu{}_{\beta\gamma\delta},\\
 \delta G_{\alpha\beta}&=\delta R_{\alpha\beta}-\tfrac12 h_{\alpha\beta}\bar R-\tfrac12\bar g_{\alpha\beta}(\bar g^{\mu\nu}\delta R_{\mu\nu}-h^{\mu\nu}\bar R_{\mu\nu}).
\end{aligned}
\label{eq:linear_curvature}
\end{equation}
For example, Eq.~\eqref{eq:bg_derivative} gives $\partial_{\lambda_{\rm bg}}g^{tt}|_{\lambda_{\rm bg}=0}=A_1/f^2$ and $\partial_{\lambda_{\rm bg}}g^{yy}|_{\lambda_{\rm bg}=0}=b$. We vary the connection, Riemann tensor and Ricci contractions ($\delta R_{\beta\delta}=\delta R^\alpha{}_{\beta\alpha\delta}$) before setting $\lambda_{\rm bg}=0$.

\par\noindent\textit{$2+2$ decomposition of the curvature.}---Spherical symmetry separates the curvature into time--radial, mixed and angular components, which simplifies the calculation of the radial sources. For a general static time--radial metric $g_{ab}=\operatorname{diag}(-A,B^{-1})$, use its covariant derivative $\nabla_a$, set $\kappa_a=y_a/y$, and let $Y_{ab}=\nabla_a\nabla_b y$. The additional four-dimensional connection coefficients are $\Gamma^a_{AB}=-yy^a\Omega_{AB}$, $\Gamma^A_{aB}=\kappa_a\delta^A_B$ and the intrinsic sphere connection. The nonzero curvature blocks are the time--radial Riemann tensor together with
\begin{equation}
 R_{aAbB}=-yY_{ab}\Omega_{AB},\qquad R_{ABCD}=y^2(1-B)(\Omega_{AC}\Omega_{BD}-\Omega_{AD}\Omega_{BC}).
\end{equation}
In particular $R^{(4)}=R^{(2)}-4\Box_2 y/y+2(1-B)/y^2$, where $\Box_2$ is the two-dimensional wave operator for the time--radial metric. The following component operators are evaluated on Schwarzschild in the Gauss--Bonnet contribution, but on general $A,B$ before the background derivative of the Einstein contribution is taken. All time--radial indices are raised with the corresponding two-dimensional metric. On Schwarzschild set $\Phi_\Omega=y^a\partial_a\phi/y$ so that $\Phi_{AB}=y^2\Phi_\Omega\Omega_{AB}$. In the following background-response calculation, $\Psi$ denotes the zeroth-order master solution.

\par\noindent\textit{Odd source.}---Define the connection coefficient $\mathsf L^a{}_b$ by $\delta\Gamma^a_{bA}=\mathsf L^a{}_b\mathcal X_A$. The remaining connection variations are
\begin{equation}
\begin{alignedat}{2}
 \mathsf L^a{}_b&=\tfrac12 g^{ac}(\nabla_b h_c-\nabla_c h_b-2\kappa_bh_c),&\qquad
 \delta\Gamma^A_{bc}&=y^{-2}\nabla_{(b}h_{c)}\mathcal X^A,\\
 \delta\Gamma^A_{bB}&=\frac{h_b}{2y^2}(\mathcal D_B\mathcal X^A-\mathcal D^A\mathcal X_B),&\qquad
 \delta\Gamma^a_{AB}&=h^a\mathcal X_{AB},\\
 \delta\Gamma^A_{BC}&=(\kappa^a h_a)\Omega_{BC}\mathcal X^A,
 &\qquad \delta\Gamma^a_{bc}&=0.
\end{alignedat}
\label{eq:odd_conn}
\end{equation}
The trace of this connection variation vanishes. Taking its divergence, including the mixed time--radial and angular connection terms, gives $\delta G_{aA}=\mathcal E_a\mathcal X_A$ at general $A,B$, where
\begin{equation}
 \mathcal E_a=\nabla_b \mathsf L^b{}_a+\kappa_b \mathsf L^b{}_a+\kappa^b\nabla_{(a}h_{b)}-\kappa_a\kappa^b h_b+\frac{J_{\ell}}{2y^2}h_a-\frac{R^{(4)}}2 h_a.
 \label{eq:odd_Eop}
\end{equation}
The $J_{\ell}$ term follows from $\mathcal D_B(\mathcal D_A\mathcal X^B-\mathcal D^B\mathcal X_A)=J_{\ell}\mathcal X_A$. For the Gauss--Bonnet term, define the Schwarzschild curvature amplitudes by $\delta R_{acAd}=\mathcal C_{acd}\mathcal X_A$ and $\Omega^{CD}\delta R_{aCAD}=\mathcal C_{a\Omega}\mathcal X_A$. We find
\begin{equation}
\begin{aligned}
 \mathcal C_{acd}&=-\kappa_a\bar\nabla_{(c}h_{d)}-\kappa_c \mathsf L_{ad}-\bar\nabla_d \mathsf L_{ac}-\frac{Y_{cd}}y h_a,\\
 \mathcal C_{a\Omega}&=\left(\frac{L_{\ell}}2+1-f\right)h_a-y y_a\kappa^b h_b-y y^b \mathsf L_{ab}.
\end{aligned}
\label{eq:odd_Rop}
\end{equation}
The first line follows from $\bar\nabla_A\delta\Gamma^b_{dc}-\bar\nabla_d\delta\Gamma^b_{Ac}$ together with the variation of the metric used to lower the first curvature index. The second follows using $\mathcal D^C\mathcal X_{AC}=-L_{\ell}\mathcal X_A/2$. The mixed raised Hessian variation is
\begin{equation}
 \delta(\nabla^B\nabla^b\phi)=-\frac{\mathcal X^B}{y^2}\left(h^e\Phi_e{}^b+\Phi_\Omega h^b+\bar g^{bc}\mathsf L^k{}_c\partial_k\phi\right).
\end{equation}
Contracting these expressions in Eq.~\eqref{eq:deltaH}, using $\delta_-\phi=0$, gives the independent odd source components
\begin{equation}
\begin{aligned}
 \mathcal I_a&=\frac U2 h_a+4\Phi^{cd}\mathcal C_{acd}+\frac{4\Phi_\Omega}{y^2}\mathcal C_{a\Omega}-\frac{4Y_{ab}}y\left(h^e\Phi_e{}^b+\Phi_\Omega h^b+\bar g^{bc}\mathsf L^k{}_c\partial_k\phi\right),\\
 \mathscr P^a&=-2\bar g^{ac}\left[\mathcal I_c+\left.\frac{\dd}{\dd\lambda_{\rm bg}}\mathcal E_c[g(f+\lambda_{\rm bg}A_1,f+\lambda_{\rm bg}b),h]\right|_{\lambda_{\rm bg}=0}\right].
\end{aligned}
\label{eq:odd_independent}
\end{equation}
For $\mathscr P^t$ and $\mathscr P^y$ the prefactors of the bracket are $2/f$ and $-2f$, respectively. Conservation fixes the remaining odd source (Sec.~\ref{sec:projection}).

\par\noindent\textit{Even source.}---For the even-parity time--radial metric perturbations, take the trace with the general two-dimensional metric, $H=g^{ab}H_{ab}$, before differentiating the background, and define
\begin{equation}
\begin{aligned}
 \mathsf M^a{}_{bc}&=\tfrac12g^{ad}(\nabla_b H_{dc}+\nabla_c H_{db}-\nabla_d H_{bc}),\\
 \mathsf N^a&=yy^b H^a{}_b-yy^aK-\tfrac12 y^2\nabla^a K,\qquad T_a=\partial_a(H/2+K).
\end{aligned}
\end{equation}
These arise from $\delta\Gamma^a_{bc}=\mathsf M^a{}_{bc}\mathcal Y$, $\delta\Gamma^a_{AB}=\mathsf N^a\Omega_{AB}\mathcal Y$, and the trace $\delta\Gamma^\alpha_{a\alpha}=T_a\mathcal Y$. The other components are
\begin{equation*}
\begin{alignedat}{2}
 \delta\Gamma^A_{bc}&=-H_{bc}\mathcal Y^A/(2y^2), &\qquad \delta\Gamma^a_{bA}&=H^a{}_b\mathcal Y_A/2,\\
 \delta\Gamma^A_{bB}&=\partial_b K\delta^A_B\mathcal Y/2, &\qquad \delta\Gamma^A_{BC}&=K(\delta^A_C\mathcal Y_B+\delta^A_B\mathcal Y_C-\Omega_{BC}\mathcal Y^A)/2.
\end{alignedat}
\end{equation*}
The independent Ricci components, before evaluating the background derivative, are
\begin{equation}
\begin{aligned}
 \mathcal R_{ab}&=\nabla_c \mathsf M^c{}_{ab}+2\kappa_c \mathsf M^c{}_{ab}+\frac{J_{\ell}}{2y^2}H_{ab}-\kappa_a\partial_b K-\kappa_b\partial_a K-\nabla_b T_a,\\
 \mathcal R_L&=\nabla_c \mathsf N^c+\tfrac12 J_{\ell}K+yy^c(\partial_c K-T_c)+\tfrac14 J_{\ell} H .
\end{aligned}
\end{equation}
Here $\mathcal R_{ab}$ is the coefficient of $\mathcal Y$ in $\delta R_{ab}$ and $\mathcal R_L$ that in $\Omega^{AB}\delta R_{AB}/2$. The scalar variation has coefficient $\mathcal R=g^{ab}\mathcal R_{ab}+2\mathcal R_L/y^2-H^{ab}R_{ab}-2K R_\Omega$, where $R_\Omega=(1-B-y\Box_2 y)/y^2$ and $R_{ab}=R^{(2)}g_{ab}/2-2Y_{ab}/y$ are the background four-dimensional Ricci components. Consequently the Einstein coefficients for the background differentiation are
\begin{equation}
 \mathcal E_{ab}=\mathcal R_{ab}-\tfrac12 R^{(4)}H_{ab}-\tfrac12g_{ab}\mathcal R,\qquad
 \mathcal E_L=\mathcal R_L/y^2-\tfrac12 R^{(4)}K-\tfrac12\mathcal R.
 \label{eq:even_Eop}
\end{equation}
Write $\delta\phi=\varphi_{\ell}\mathcal Y$ as in Eq.~\eqref{eq:deltagb} and define the curvature amplitudes by $\delta R_{acbd}=\mathcal C_{acbd}\mathcal Y$ and $\tfrac12\Omega^{AB}\delta R_{aAbB}=\mathcal C_{ab}^{\Omega}\mathcal Y$. The coefficients needed in Eq.~\eqref{eq:deltaH} are
\begin{equation}
\begin{aligned}
 \mathcal C_{acbd}&=\bar g_{ae}(\bar\nabla_b \mathsf M^e{}_{dc}-\bar\nabla_d \mathsf M^e{}_{bc})+H_{ae}\bar R^e{}_{cbd},\\
 \mathcal C_{ab}^{\Omega}&=\tfrac14 J_{\ell} H_{ab}+\bar\nabla_b \mathsf N_a-\kappa_b \mathsf N_a+\tfrac12yy_a\partial_b K-yy^c \mathsf M_{abc}-yH_a{}^c Y_{bc},\\
 \mathcal C_\Omega&=\tfrac12 J_{\ell}K+\kappa_a\mathsf N^a-\tfrac12yy^a\partial_aK+(1-f)K.
\end{aligned}
\end{equation}
The last coefficient multiplies $y^2(\Omega_{AB}\Omega_{CD}-\Omega_{AD}\Omega_{CB})\mathcal Y$ in $\delta R_{ACBD}$. The time--radial components and angular trace of the variation of the raised covariant Hessian of $\phi$ are
\begin{equation}
\begin{aligned}
 \mathcal J^{ab}&=\bar\nabla^a\bar\nabla^b\varphi_{\ell}-H^{ac}\Phi_c{}^b-H^{bc}\Phi_c{}^a-\bar g^{ac}\bar g^{bd}\mathsf M^e{}_{cd}\partial_e\phi,\\
 \mathcal J_\Omega&=\frac{-J_{\ell}\varphi_{\ell}/2+yy^a\partial_a\varphi_{\ell}-2y^2K\Phi_\Omega-\mathsf N^a\partial_a\phi}{y^4}.
\end{aligned}
\end{equation}
The independent coefficients of $\delta\mathcal H^{(F_0)}$ follow by contracting the curvature blocks, giving
\begin{equation}
\begin{aligned}
 \mathcal I_{ab}&=\tfrac12 U H_{ab}+\tfrac12\bar g_{ab}\overline{\mathcal G}\varphi_{\ell}+4\Phi^{cd}\mathcal C_{acbd}+\frac{8\Phi_\Omega}{y^2}\mathcal C_{ab}^{\Omega}+4\bar R_{acbd}\mathcal J^{cd}-8yY_{ab}\mathcal J_\Omega,\\
 \mathcal I_L&=\tfrac12 UK+\tfrac12\overline{\mathcal G}\varphi_{\ell}+\frac4{y^2}(\Phi^{cd}\mathcal C_{cd}^{\Omega}+\Phi_\Omega\mathcal C_\Omega)-\frac4yY_{cd}\mathcal J^{cd}+4(1-f)\mathcal J_\Omega .
\end{aligned}
\end{equation}
The independent sources are therefore
\begin{equation*}
 \mathscr Q^{ab}=-\bar g^{ac}\bar g^{bd}(\mathcal I_{cd}+\partial_{\lambda_{\rm bg}}\mathcal E_{cd}\big|_{\lambda_{\rm bg}=0}),\qquad \mathscr Q^\flat=-2(\mathcal I_L+\partial_{\lambda_{\rm bg}}\mathcal E_L\big|_{\lambda_{\rm bg}=0}),
\end{equation*}
where $\partial_{\lambda_{\rm bg}}$ denotes the metric derivative of Eq.~\eqref{eq:bg_derivative} and all curvature coefficients $\mathcal I$ are evaluated on Schwarzschild. The vector and tensor sources are obtained from Eq.~\eqref{eq:evenconservation} as
\begin{equation}
 \mathscr Q^a=\frac{2y^2}{J_{\ell}}(\bar\nabla_b\mathscr Q^{ab}+2\kappa_b\mathscr Q^{ab}-\kappa^a\mathscr Q^\flat),\qquad \mathscr Q^\sharp=\frac{2y^2}{L_{\ell}}(\bar\nabla_a\mathscr Q^a+2\kappa_a\mathscr Q^a+\mathscr Q^\flat).
 \label{eq:dependent_sources}
\end{equation}

\subsection{Order-reduced radial coefficients}\label{app:radial_coefficients}
We obtain $\phi,U$ from $F_0$ and $b,\delta_1$ from Eqs.~\eqref{bg1} and \eqref{bg2}. The independent sources are evaluated using the vacuum reconstruction \eqref{eq:odd_reconstruction} or \eqref{eq:even_reconstruction}, keeping $A,B$ general until the Einstein background derivative \eqref{eq:bg_derivative} has been taken. The remaining sources follow from conservation on Schwarzschild. After projection and differentiation, the background equations and radial recursion \eqref{eq:recursion} reduce the source to terms in $\Psi$ and $D\Psi$, without additional integration constants.
The resulting order-reduced background-response coefficients $\mathscr A_\pm^{(F_0)},\mathscr B_\pm^{(F_0)}$ enter Eq.~\eqref{sourced}.
\par\noindent\textit{Odd parity.}---The explicit coefficients are
\begin{equation}
\begin{aligned}
 \mathscr B_-^{(F_0)}&=\frac b{y-2}+\frac y2 U-\frac{8(y^2-6y+7)}{y^4}\phi' +\frac{8(y-2)^2}{y^3}\phi''-\frac{4(y-2)^2}{y^2}\phi^{(3)},\\[2.5pt]
 \mathscr A_-^{(F_0)}&=\left[\frac{1-2n}{y^2}+\frac{2\hat\omega^2}{f}\right]b+2\hat\omega^2\delta_1+\frac f2 U +\frac{8(y-2)(ny^2-3ny+y^2-9y+17)}{y^6}\phi'\\
 &\qquad{}+\frac{4(y-2)}{y^5}\big[-2ny^2+4ny+\hat\omega^2y^4-2y^2+10y-10\big]\phi'' +\frac{4(y-2)^2}{y^4}\phi^{(3)} .
\end{aligned}
\label{eq:rawodd}
\end{equation}
\par\noindent\textit{Even parity.}---
\begingroup
\setlength{\jot}{1.5pt}
\allowdisplaybreaks[3]
Use the same projection and reduction and group the coefficients by radial function,
\begin{equation}
\begin{aligned}
 (\mathfrak b_0,\ldots,\mathfrak b_6)&=(b,\delta_1,U,\phi',\phi'',\phi^{(3)},\phi^{(4)}),\\
 \mathscr A_+^{(F_0)}&=\sum_{j=0}^6(\mathscr A_j^{(0)}+\hat\omega^2 \mathscr A_j^{(2)})\mathfrak b_j,\qquad
 \mathscr B_+^{(F_0)}=\sum_{j=0}^6(\mathscr B_j^{(0)}+\hat\omega^2 \mathscr B_j^{(2)})\mathfrak b_j.
\end{aligned}
\end{equation}
All unlisted coefficients vanish. Primes in these expressions are $y$ derivatives. There are 22 nonzero coefficients before normalization. The frequency-dependent entries determine $a_{\phi,+}$ by Eq.~\eqref{eq:freqtest}. The other entries give Eqs.~\eqref{eq:pol_first}--\eqref{eq:pol_last} upon applying Eq.~\eqref{eq:canon_reduction}.
\subsubsection{Coefficients of \texorpdfstring{$\mathscr A_+^{(F_0)}$}{A+}}\label{app:rawA}
\vspace{-0.65\baselineskip}
\begin{flalign}
 \mathscr A_{0}^{(0)} &= - \frac{1}{y^{4} (n+1) d^{4}}\mathcal P_{A,0}^{(0)}, &&\\*
 \mathcal P_{A,0}^{(0)} &= 2 y^{6}\,n^{6} +5 y^{5} (y + 4)\,n^{5} +y^{4} (y^{2} + 62 y + 60)\,n^{4} -y^{3} (2 y^{3} - 39 y^{2} - 198 y - 96)\,n^{3} &&\notag\\*
  &\quad {}-3 y^{2} (y^{3} - 47 y^{2} - 106 y - 18)\,n^{2} +9 y (31 y^{2} + 9 y + 12)\,n +108 (2 y^{2} - y + 1). &&\notag\\[2pt]
 \mathscr A_{0}^{(2)} &= \frac{1}{(n+1) (y-2) d^{3}}\mathcal P_{A,0}^{(2)}, &&\\*
 \mathcal P_{A,0}^{(2)} &= 2 y^{4}\,n^{4} +2 y^{3} (y + 11)\,n^{3} +2 y^{2} (11 y + 45)\,n^{2} +3 y (y^{2} + 18 y + 66)\,n -9 (y^{2} - 10 y - 16). &&\notag\\[2pt]
 \mathscr A_{1}^{(2)} &= 2. &&\\[2pt]
 \mathscr A_{2}^{(0)} &= - \frac{y - 2}{2 y^{2} (n+1) d^{4}}\mathcal P_{A,2}^{(0)}, &&\\*
 \mathcal P_{A,2}^{(0)} &= 3 y^{5}\,n^{5} -y^{4} (y - 40)\,n^{4} -y^{3} (4 y^{2} - 7 y - 192)\,n^{3} &&\notag\\*
  &\quad {}-3 y^{2} (y + 3) (7 y - 46)\,n^{2} +9 y (5 y + 61)\,n +54 (y + 5). &&\notag\\[2pt]
 \mathscr A_{2}^{(2)} &= \frac{y^{2} (2 n^{2} y^{2} - 6 n y^{2} + 28 n y - 21 y + 72)}{2 (n+1) d^{2}}. &&\\[2pt]
 \mathscr A_{3}^{(0)} &= \frac{8 (y-2)}{3 y^{7} (n+1) d^{4}}\mathcal P_{A,3}^{(0)}, &&\\*
 \mathcal P_{A,3}^{(0)} &= 3 y^{7}\,n^{7} +6 y^{6} (2 y + 3)\,n^{6} +y^{5} (17 y^{2} + 75 y + 15)\,n^{5} +2 y^{4} (4 y^{3} + 63 y^{2} + 45 y - 63)\,n^{4} &&\notag\\*
  &\quad {}+3 y^{3} (23 y^{3} + 100 y^{2} - 102 y - 153)\,n^{3} +9 y^{2} (25 y^{3} + 15 y^{2} - 102 y - 90)\,n^{2} &&\notag\\*
  &\quad {}+27 y (16 y^{3} - 41 y^{2} + 31 y - 81)\,n +81 (4 y^{3} - 17 y^{2} + 26 y - 30). &&\notag\\[2pt]
 \mathscr A_{3}^{(2)} &= - \frac{8 (n y^{2} - 4 n y + y^{2} + 5 y - 24)}{y^{3} (n+1) d}. &&\\[2pt]
 \mathscr A_{4}^{(0)} &= - \frac{8 (y-2)}{3 y^{6} (n+1) d^{4}}\mathcal P_{A,4}^{(0)}, &&\\*
 \mathcal P_{A,4}^{(0)} &= y^{6} (6 y - 13)\,n^{6} +2 y^{5} (7 y^{2} + 10 y - 54)\,n^{5} +y^{4} (8 y^{3} + 108 y^{2} - 153 y - 246)\,n^{4} &&\notag\\*
  &\quad {}+3 y^{4} (25 y^{2} + 63 y - 247)\,n^{3} +9 y^{2} (26 y^{3} - 17 y^{2} - 112 y + 69)\,n^{2} &&\notag\\*
  &\quad {}+27 y (16 y^{3} - 51 y^{2} + 45 y - 16)\,n +81 (y-2) (4 y^{2} - 11 y + 11). &&\notag\\[2pt]
 \mathscr A_{4}^{(2)} &= {}\frac{4(y-2)}{3y^{2}(n+1)d^{2}}
 \big[5n^{3}y^{3}+5n^{2}y^{3}+36n^{2}y^{2} +36ny^{2}+63ny+45y+36\big]. &&\\[2pt]
 \mathscr A_{5}^{(0)} &= \frac{4 (y-2)^{2}}{3 y^{5} (n+1) d^{3}}\mathcal P_{A,5}^{(0)}, &&\\*
 \mathcal P_{A,5}^{(0)} &= y^{5}\,n^{5} +y^{4} (4 y - 3)\,n^{4} +3 y^{3} (y^{2} + 10 y - 25)\,n^{3} &&\notag\\*
  &\quad {}+3 y^{2} (11 y^{2} + 5 y - 69)\,n^{2} +18 y (5 y^{2} - 10 y - 3)\,n +27 (y-2) (4 y - 7). &&\notag\\[2pt]
 \mathscr A_{5}^{(2)} &= - \frac{16 (y-2)^{2}}{y (n+1) d}. &&\\[2pt]
 \mathscr A_{6}^{(0)} &= {}-\frac{4(y-2)^{3}}{3y^{4}(n+1)d^{2}}
 \big[n^{3}y^{3}+n^{2}y^{3}+3n^{2}y^{2} +3ny^{2}+9y-18\big]. &&
\end{flalign}
\subsubsection{Coefficients of \texorpdfstring{$\mathscr B_+^{(F_0)}$}{B+}}\label{app:rawB}
\vspace{-0.65\baselineskip}
\begin{flalign}
 \mathscr B_{0}^{(0)} &= \frac{1}{y^{2} (n+1) (y-2) d^{3}}\mathcal P_{B,0}^{(0)}, &&\\*
 \mathcal P_{B,0}^{(0)} &= y^{5}\,n^{4} +y^{3} (3 y^{2} + 5 y + 4)\,n^{3} +y^{2} (2 y^{3} + 9 y^{2} + 45 y - 12)\,n^{2} &&\notag\\*
  &\quad {}+3 y (y^{3} + 20 y^{2} - y + 12)\,n +36 (2 y^{2} - y + 1). &&\notag\\[2pt]
 \mathscr B_{0}^{(2)} &= \frac{2 y^{2} (n y^{2} - 4 n y + 6 y - 18)}{(n+1) (y-2) d^{2}}. &&\\[2pt]
 \mathscr B_{2}^{(0)} &= \frac{1}{2 (n+1) d^{3}}\mathcal P_{B,2}^{(0)}, &&\\*
 \mathcal P_{B,2}^{(0)} &= y^{4}\,n^{4} +y^{3} (y + 11)\,n^{3} +y^{2} (4 y^{2} - 7 y + 63)\,n^{2} +3 y (7 y^{2} - 20 y + 61)\,n +18 (y + 5). &&\notag\\[2pt]
 \mathscr B_{2}^{(2)} &= - \frac{y^{4}}{(n+1) d}. &&\\[2pt]
 \mathscr B_{3}^{(0)} &= - \frac{8}{3 y^{5} (n+1) d^{3}}\mathcal P_{B,3}^{(0)}, &&\\*
 \mathcal P_{B,3}^{(0)} &= y^{5} (y-2)\,n^{5} +y^{4} (y^{2} + 13 y - 33)\,n^{4} +3 y^{3} (10 y^{2} - 7 y - 39)\,n^{3} &&\notag\\*
  &\;\hbox{\medmuskip=2.75mu $\displaystyle{}+3 y^{2} (5 y^{3} + 24 y^{2} - 69 y - 63)\,n^{2} +9 y (11 y^{3} - 34 y^{2} + 40 y - 81)\,n +27 (4 y^{3} - 17 y^{2} + 26 y - 30).$} &&\notag\\[2pt]
 \mathscr B_{3}^{(2)} &= \frac{16 (y - 3)}{y (n+1) d}. &&\\[2pt]
 \mathscr B_{4}^{(0)} &= \frac{8 (y-2)}{3 y^{4} (n+1) d^{3}}\mathcal P_{B,4}^{(0)}, &&\\*
 \mathcal P_{B,4}^{(0)} &= y^{5}\,n^{5} +y^{4} (y + 9)\,n^{4} +3 y^{3} (6 y + 5)\,n^{3} &&\notag\\*
  &\quad {}+3 y^{2} (y + 9) (3 y - 2)\,n^{2} +9 y (10 y^{2} - 13 y + 8)\,n +27 (4 y^{2} - 11 y + 11). &&\notag\\[2pt]
 \mathscr B_{4}^{(2)} &= - \frac{16 (y-2)}{(n+1) d}. &&\\[2pt]
 \mathscr B_{5}^{(0)} &= {}-\frac{4(y-2)^{2}}{y^{3}(n+1)d^{2}}
 \big[n^{3}y^{3}+n^{2}y^{3}+5n^{2}y^{2} +5ny^{2}+3ny+12y-21\big]. &&\\[2pt]
 \mathscr B_{6}^{(0)} &= \frac{4 (y-2)^{3}}{y^{2} (n+1) d}. &&
\end{flalign}
\endgroup

\section{Radiative-response sources and reduced variation}\label{app:radiative}
\subsection{Metric curvature contractions and sources}\label{app:radiative_sources}
For the exterior curvature contractions, we use the principal radial null tetrad
\begin{equation}
 \ell_{\rm NP}^\alpha=\frac{(f^{-1/2},f^{1/2},0,0)}{\sqrt2},\quad
 n_{\rm NP}^\alpha=\frac{(f^{-1/2},-f^{1/2},0,0)}{\sqrt2},\quad
 m_{\rm NP}^\alpha=\frac{(0,0,1,i\csc\theta)}{\sqrt2y}.
\end{equation}
With $I_{\rm NP}=\mathsf I/2$ and $J_{\rm NP}=\mathsf J/6$, the quadratic part of $\Ree(\mathsf I^3-6\mathsf J^2)$ is $648u^4\Ree(\delta\psi_0\delta\psi_4)$. In this frame the extreme Weyl components are gauge invariant to linear order on the type-D background. The coordinate mixed-curvature variations determine their quadratic product. In even parity the trace-free part of the mixed-curvature variation is
\begin{equation}
 \delta R_{aAbB}^{\rm TF}=-\tfrac12 H_{ab}\mathcal Y_{AB}.
\end{equation}
The odd curvature combinations $A_{\rm o},B_{\rm o}$ are defined in Sec.~\ref{sec:rad_action}.
For axisymmetric harmonics, the null contractions are obtained from $\delta R_{t\theta t\varphi}/f+f\delta R_{y\theta y\varphi}=\mathcal X_{\theta\varphi}A_{\rm o}$ and $\delta R_{t\theta y\varphi}+\delta R_{y\theta t\varphi}=\mathcal X_{\theta\varphi}B_{\rm o}$. In the odd channel the contractions with $m_{\rm NP}^A$ and its conjugate give the two factors proportional to $(A_{\rm o}\pm B_{\rm o})/(2y^2)$, while in the even channel they give the factors proportional to $(H_0+H_2\pm2H_1)/(4y^2)$. More explicitly the odd product is $(A_{\rm o}^2-B_{\rm o}^2)\mathcal X_{AB}\mathcal X^{AB}/(8y^4)$ and the even product is $[(H_0+H_2)^2-4H_1^2]\mathcal Y_{AB}\mathcal Y^{AB}/(32y^4)$, with indices on the harmonics raised by $\Omega^{AB}$. Multiplying by the radial volume factor $y^2$ and using $\int \mathcal Y_{AB}\mathcal Y^{AB}\dd\Omega=\int \mathcal X_{AB}\mathcal X^{AB}\dd\Omega=J_{\ell} L_{\ell}/2$ gives the metric quadratic actions.
Applying Eq.~\eqref{eq:source_norm_odd} to the odd radiative action and integrating derivatives of $\delta h_a$ by parts gives, with $c_{\tau,-}=\tau L_{\ell}/(16y^2)$,
\begin{align}
 \mathscr P^t&=-\partial_t(2c_{\tau,-}A_{\rm o}/f)+(2c_{\tau,-}B_{\rm o})'+(2c_{\tau,-}f'/f)B_{\rm o},\\*
 \mathscr P^y&=-(2c_{\tau,-}fA_{\rm o})'+\partial_t(2c_{\tau,-}B_{\rm o}).
\end{align}
Equation~\eqref{eq:source_norm_even} gives the even source
\begin{equation}
 \mathscr Q^{tt}=\frac{2c_{\tau,+}}{y^2f}(H_0+H_2),\qquad
 \mathscr Q^{yy}=\frac{2c_{\tau,+}f}{y^2}(H_0+H_2),\qquad
 \mathscr Q^{ty}=-\frac{4c_{\tau,+}}{y^2}H_1,
 \label{eq:radiative_Q}
\end{equation}
where $c_{\tau,+}=\tau J_{\ell}L_{\ell}/(64y^2)$. Thus $\mathscr Q_{\rm tr}=\mathscr Q^\flat=0$. Equation~\eqref{eq:dependent_sources}, with $\mathscr Q^\flat=0$, determines the vector and tensor sources.
For this trace-free radiative source, the even projection reduces to $f\mathscr S_+=f[4\mathscr Q^y/\Lambda-\mathscr Q^\sharp/y+48\mathscr Q^{yy}/(J_{\ell}\Lambda^2)]$.

\subsection{Even-parity master action and metric source}\label{app:radiative_adjoint}
To establish Eq.~\eqref{eq:even_adjoint_match}, evaluate the metric source on the reconstructed GR solution. The variation of Eq.~\eqref{eq:actionrec}, with $\mathscr Q^{tt}=\mathscr Q^{yy}/f^2$ and $\mathscr Q^\flat=0$, yields, after integration by parts,
\begin{equation}
 \frac{\delta S_{\tau,+}^{\rm red}}{\delta\Psi}=(D^2+\partial_t^2)\left(\frac{y^3}{f}\mathscr Q^{yy}\right)
 -2D\left(z_+\frac{y^3}{f}\mathscr Q^{yy}\right)
 +2\partial_t D(y^3\mathscr Q^{ty})-2z_+\partial_t(y^3\mathscr Q^{ty}).
 \label{eq:even_adjoint}
\end{equation}
For $\mathscr Q_{\rm tr}=\mathscr Q^\flat=0$, Eq.~\eqref{eq:evenconservation} reads
\begin{align}
 \mathscr Q^y&=\frac{2y^2}{J_{\ell}}\left(\partial_t\mathscr Q^{ty}+\partial_y\mathscr Q^{yy}+\frac2y\mathscr Q^{yy}\right),\\[1.3pt]
 \mathscr Q^t&=\frac{2y^2}{J_{\ell}}\left(\frac{\partial_t\mathscr Q^{yy}}{f^2}+\partial_y\mathscr Q^{ty}+\left[\frac{f'}f+\frac2y\right]\mathscr Q^{ty}\right).
\end{align}
Substituting these identities and the angular conservation relation in Eq.~\eqref{eq:dependent_sources}, with $z_+$ from Eq.~\eqref{eq:radiative_defs}, gives Eq.~\eqref{eq:even_adjoint_match}.

\section{Metric reconstruction and regular field transformations}\label{app:metric_maps}
\subsection{Reconstruction in the presence of sources}\label{app:reconstruction}
The vacuum reconstructions satisfy all the linearized Einstein equations when $\mathcal L_\pm\Psi=0$. For a sourced perturbation, the vacuum relation $H_0=H_2$ is replaced by the trace condition below.
For completeness consider a smooth conserved source locally. Choose data on a spacelike patch satisfying the sourced linearized Hamiltonian and momentum constraints. Locally these underdetermined constraints can be solved, for example by a scalar conformal correction to the spatial metric and a longitudinal correction to the extrinsic curvature. Their principal operators are the scalar Laplacian and the divergence of the longitudinal operator, elliptic with Dirichlet data on a sufficiently small patch. Lower-order couplings do not obstruct local solvability on such a patch. Choose the remaining gauge data to set the Lorenz constraint to zero. The Einstein constraints set its normal derivative to zero, and source conservation makes its propagation equation homogeneous. The trace-reversed wave system thus supplies a local particular metric.

Let $\psi_{\rm p}$ be the projection of this metric. For any prescribed solution $\psi$ of the same sourced master equation the difference $\psi-\psi_{\rm p}$ solves the vacuum equation. Add its vacuum reconstruction to the particular metric. This gives the required field $\psi$, and two such metrics differ by a vacuum solution with zero master function, hence by gauge for $\ell\geq2$ \cite{Moncrief,MP,LenziReconstruction}. This local argument imposes no boundary data. The following component formulas give the inverse directly at a fixed Fourier frequency.

For a linear Einstein equation with source $\mathscr T$ (without the overall factor $\eps$), let $\psi_\pm$ denote its sourced master function. When reconstructing $h^{(1)}$ in Eq.~\eqref{effsource}, set $\psi_\pm=\psi_\pm^{(1)}$ as defined in Eq.~\eqref{eq:inverse_step}. In odd parity the vector equation of Ref.~\cite{MP} and the definition of the master function give
\begin{equation}
 h_a=\tfrac12\varepsilon_{ab}\bar\nabla^b(y\psi_-)+\frac{y^2}{L_{\ell}}\mathscr P_a.
 \label{eq:sourced_odd_rec}
\end{equation}
For example, the two Schwarzschild components are $h_t=D(y\psi_-)/2-fy^2\mathscr P^t/L_{\ell}$ and $h_y=y\dot\psi_-/(2f)+y^2\mathscr P^y/(fL_{\ell})$. Conservation restores the angular tensor equation. The covariant form has no horizon denominator.

For even parity use the regular Schwarzschild ingoing or outgoing chart $(v_{0,\varsigma},y)$, $v_{0,\varsigma}=t+\varsigma x_0$ with $\varsigma=+1$ or $-1$, respectively. The time--radial metric is $-f\dd v_{0,\varsigma}^2+2\varsigma\dd v_{0,\varsigma}\dd y$. The components of $H_{ab}$ are now taken in this chart. Set $H=\bar g^{ab}H_{ab}$ and $\xi_{\rm K}^a=(\partial_{v_{0,\varsigma}})^a$. Write $q_s=\mathscr Q^\sharp$, $C_s=\xi_{{\rm K}a}\xi_{{\rm K}b}\mathscr Q^{ab}$, and $c_K=(n(n+1)y^2+3ny+6)/(y^2d)$. The angular trace-free equation imposes $H=-q_s$. The master definition and this trace constraint give
\begin{align}
 H_{vv}&=y(\varsigma\partial_{v_{0,\varsigma}}+f\partial_y)K+\frac d y\left(\frac{n+1}{y}\psi_+-K\right)+f q_s,\\[1.2pt]
 H_{vy}&=-\frac{\varsigma}{2}(q_s+fH_{yy}).
\end{align}
\Needspace{9\baselineskip}
Radial derivatives in this chart are at fixed $v_{0,\varsigma}$. Component indices $v$ refer to $v_{0,\varsigma}$. Inserting these two relations into the time--radial Einstein equations and forming the Killing contraction and the $vv$ contravariant component gives the two identities
\begin{align}
 C_s&=\frac{(n+1)d}{y^3}\big[(\varsigma\partial_{v_{0,\varsigma}}+f\partial_y)\psi_++c_K\psi_+-K\big],\\[1.5pt]
 \mathscr Q^{vv}&=-\partial_y^2K-\frac2y\partial_yK-\frac{\varsigma}{y}\partial_{v_{0,\varsigma}} H_{yy}-\frac1y\partial_y q_s+\frac{n+1}{y^2}H_{yy}.
 \label{eq:even_rec_constraints}
\end{align}
These relations follow directly from the harmonic Einstein equations. In particular $C_s=f^2\mathscr Q^{vv}-2\varsigma f\mathscr Q^{vy}+\mathscr Q^{yy}$. For a Fourier mode $e^{-i\hat\omega v_{0,\varsigma}}$ they reconstruct all time--radial metric components from the specified master and source via
\begin{align}
 K&=(\varsigma\partial_{v_{0,\varsigma}}+f\partial_y)\psi_++c_K\psi_+-\frac{y^3 C_s}{(n+1)d},\\[1.3pt]
 H_{yy}&=\frac{y\partial_y^2K+2\partial_y K+\partial_y q_s+y\mathscr Q^{vv}}{(n+1)/y+\varsigma i\hat\omega}.
 \label{eq:even_rec_sourced}
\end{align}
To justify the Fourier substitution, first take the local metric just constructed in Regge--Wheeler gauge. Applying $\partial_{v_{0,\varsigma}}+i\hat\omega$ annihilates both its source and its master field. The result is therefore a vacuum perturbation with zero master field. This gauge has no residual freedom at $\ell\geq2$, so the result vanishes. The metric has the specified time dependence, and Eqs.~\eqref{eq:even_rec_constraints} fix its components uniquely wherever the denominator in Eq.~\eqref{eq:even_rec_sourced} is nonzero. The local solutions agree on overlaps in this gauge and satisfy all remaining constraints. No division by the horizon function is needed.

\par\noindent\textit{Vacuum limit.}---Independently of the nondegeneracy condition for sourced reconstruction, the vacuum reconstruction of Sec.~\ref{sec:projection} is regular for an ingoing master solution. This can be seen directly in the zeroth-order ingoing coordinates $v_{0,+}=t+x_0$, $y$. Writing $\partial_y|_{v_{0,+}}$ for a radial derivative at fixed $v_{0,+}$, the odd-parity time--radial metric amplitudes in that chart are
\begin{equation*}
 h_{v_{0,+}}=\tfrac12D(y\Psi),\qquad h_y^{\rm in}=h_y-h_t/f=-\tfrac12\partial_y|_{v_{0,+}}(y\Psi).
\end{equation*}
For even parity the ingoing time--radial metric amplitudes (with the scalar harmonic suppressed) are $fH_2$, $H_1-H_2$ and $2(H_2-H_1)/f$. From Eq.~\eqref{eq:actionrec} and $D=\partial_{v_{0,+}}+f\partial_y|_{v_{0,+}}$,
\begin{equation*}
 H_2-H_1=\frac{yf}{2}\left[(\partial_y|_{v_{0,+}})^2+2\rho_+\partial_y|_{v_{0,+}}\right]\Psi.
\end{equation*}
The apparent poles in the vacuum reconstruction thus cancel for a smooth ingoing master field.

\subsection{Regularity of the canonical field transformations}\label{app:regular_derivation}
The exterior transformations of Sec.~\ref{sec:field} give the potentials but do not on their own establish regularity. Consider first the $F_0$ response. In odd parity the geometric master field before canonical normalization is $Z_-=e^{-\eps\delta_1}\Psi_0$. Equation~\eqref{eq:rawodd} gives $S_{\rm m}=\delta_1+(4/y-10/y^2)\phi'-f\phi''+Da_{\phi,-}/2$, with the transformation coefficient of Sec.~\ref{sec:scalar_source}. Combining the two transformations cancels the intermediate metric normalization. In even parity, both the derivative and the multiplicative corrections must be checked for horizon singularities.

\Needspace{8\baselineskip}
At fixed $y$ outside the horizon, $\Psi_0=[1+\eps b(c_{Z,1}D+c_{Z,0})]Z_+$ to first order. In static coordinates $(t,y)$ the numerator in Eq.~\eqref{eq:geom_even} is $B^2\widetilde h_{yy}-yB\widetilde K'$. Expanding about $B=f$ and using the leading amplitudes $\widetilde h_{yy}=H_2/f$ and $\widetilde K=K$ in RW gauge gives
\[
 \Psi_0-Z_+=\frac{\eps yb}{(n+1)(n+3/y)}(-2H_2+yK')+O(\eps^2).
\]
Substituting the zeroth-order reconstruction in this difference gives
\begin{align}
 c_{Z,1}&=\frac{y^2[n(n-1)y^2+9ny+12]}{(n+1)(y-2)d^2},\\[2pt]
 c_{Z,0}&=\frac{y^4\hat\omega^2}{(n+1)(y-2)d}-\frac{n^2(n+1)y^3+6n^2y^2+27ny+36}{(n+1)d^3}.
\end{align}
For the even $F_0$ response, combine the normalization correction $S_{\rm m}$ of Sec.~\ref{sec:field} with the transformation coefficient in Eq.~\eqref{eq:scalar_generator}.
The pole of the derivative coefficient cancels by the exact identity
\begin{equation}
 a_b-c_{Z,1}=\frac{3y^2}{2(n+1)d}.\label{pole}
\end{equation}
For $Z_+=[1+\eps((a_{\phi,+}-bc_{Z,1})D+\mathcal M)]\Psi_+$, with $\mathcal M=S_{\rm m}-Da_{\phi,+}/2-bc_{Z,0}$, the remaining regularity condition is
\begin{equation}
 \mathcal M'=\frac{\mathscr B+Dh_g}{2f}-\frac{\dd}{\dd y}\left(\frac{Da_{\phi,+}}{2}+bc_{Z,0}\right).\label{Mprime}
\end{equation}
Substituting the projected coefficient $\mathscr B$ and Eqs.~\eqref{bg1}--\eqref{bg2} into Eq.~\eqref{Mprime} gives the following local expression for the multiplicative correction
\begin{equation}
 \mathcal M=m_b b+m_U U+m_1\phi'+m_2\phi''.\label{Mclosed}
\end{equation}
Its coefficients are
\begin{align}
 m_b&=-\frac{9(y-2)}{2(n+1)d^2},\qquad m_U=-\frac{3y^2(y-2)}{4(n+1)d^2},\\*
 m_1&=\frac{2}{3y^3(n+1)d}\big[2n^3y^3+2n^2y^3+9n^2y^2+15ny^2-3ny +6y^2-21y+36\big],\\*
 m_2&=-\frac{y-2}{3y^2(n+1)d^2}\big[n^3y^3+n^2y^3-6n^2y^2-6ny^2 -27ny+9y-72\big].
\end{align}
Substitution of $S_{\rm m}=\mathcal M+Da_{\phi,+}/2+bc_{Z,0}$ verifies $D S_{\rm m}=(\mathscr B+Dh_g)/2$ and $S_{\rm m}(\infty)=0$, fixing the integration constant. Together with Eq.~\eqref{pole}, this removes the pole and any logarithmic term. The regular derivative coefficient for the even background response is $a_{\rm reg}=a_{\phi,+}-bc_{Z,1}$, obtained from Eq.~\eqref{eq:scalar_generator} using Eq.~\eqref{pole}.
The radiative normalization correction $s_{\tau,\pm}=k_\pm/2-w_\pm V_{\pm,0}$ follows from the two field substitutions leading to Eq.~\eqref{eq:tau_action_shift}, since the term containing $\mathcal L_\pm$ vanishes at zeroth order. It is regular since $w_\pm V_{\pm,0}=\sigma_\pm\tau U_{\pm,0}/8$, and $k_\pm$ is regular by Eq.~\eqref{eq:radiative_k}.

\par\medskip\Needspace{5\baselineskip}
\begingroup
\setlength{\emergencystretch}{1em}
\renewcommand{\bibfont}{\small\setlength{\baselineskip}{11.8pt}}
\interlinepenalty=10000
\setlength{\bibsep}{0pt}

\endgroup

\begin{thebibliography}{99}\label{sec:refs}
\bibitem{ReggeWheeler} T. Regge and J. A. Wheeler, Stability of a Schwarzschild singularity, \href{https://doi.org/10.1103/PhysRev.108.1063}{Phys. Rev. \textbf{108}, 1063 (1957)}.
\bibitem{Zerilli} F. J. Zerilli, Effective potential for even-parity Regge--Wheeler gravitational perturbation equations, \href{https://doi.org/10.1103/PhysRevLett.24.737}{Phys. Rev. Lett. \textbf{24}, 737 (1970)}.
\bibitem{Moncrief} V. Moncrief, Gravitational perturbations of spherically symmetric systems. I. The exterior problem, \href{https://doi.org/10.1016/0003-4916(74)90173-0}{Ann. Phys. (N.Y.) \textbf{88}, 323 (1974)}.
\bibitem{MP} K. Martel and E. Poisson, Gravitational perturbations of the Schwarzschild spacetime: A practical covariant and gauge-invariant formalism, \href{https://doi.org/10.1103/PhysRevD.71.104003}{Phys. Rev. D \textbf{71}, 104003 (2005)}, \href{https://arxiv.org/abs/gr-qc/0502028}{arXiv:gr-qc/0502028}.
\bibitem{ChandraDetweiler} S. Chandrasekhar and S. Detweiler, The quasi-normal modes of the Schwarzschild black hole, \href{https://doi.org/10.1098/rspa.1975.0112}{Proc. R. Soc. Lond. A \textbf{344}, 441 (1975)}.
\bibitem{BertiReview} E. Berti, V. Cardoso and A. O. Starinets, Quasinormal modes of black holes and black branes, \href{https://doi.org/10.1088/0264-9381/26/16/163001}{Class. Quantum Grav. \textbf{26}, 163001 (2009)}, \href{https://arxiv.org/abs/0905.2975}{arXiv:0905.2975}.
\bibitem{Chandrasekhar75} S. Chandrasekhar, On the equations governing the perturbations of the Schwarzschild black hole, \href{https://doi.org/10.1098/rspa.1975.0066}{Proc. R. Soc. Lond. A \textbf{343}, 289 (1975)}.
\bibitem{GlampedakisDarboux} K. Glampedakis, A. D. Johnson and D. Kennefick, Darboux transformation in black hole perturbation theory, \href{https://doi.org/10.1103/PhysRevD.96.024036}{Phys. Rev. D \textbf{96}, 024036 (2017)}, \href{https://arxiv.org/abs/1702.06459}{arXiv:1702.06459}.
\bibitem{LenziDarboux} M. Lenzi and C. F. Sopuerta, Darboux covariance: A hidden symmetry of perturbed Schwarzschild black holes, \href{https://doi.org/10.1103/PhysRevD.104.124068}{Phys. Rev. D \textbf{104}, 124068 (2021)}, \href{https://arxiv.org/abs/2109.00503}{arXiv:2109.00503}.
\bibitem{Nakashi} K. Nakashi, M. Kimura, H. Motohashi and K. Takahashi, Probing higher curvature gravity via ringdown with overtones, \href{https://doi.org/10.1103/gv7l-hr54}{Phys. Rev. D \textbf{113}, 104026 (2026)}, \href{https://arxiv.org/abs/2512.22728v2}{arXiv:2512.22728v2}.
\bibitem{Donoghue} J. F. Donoghue, General relativity as an effective field theory: The leading quantum corrections, \href{https://doi.org/10.1103/PhysRevD.50.3874}{Phys. Rev. D \textbf{50}, 3874 (1994)}, \href{https://arxiv.org/abs/gr-qc/9405057}{arXiv:gr-qc/9405057}.
\bibitem{Ruhdorfer} M. Ruhdorfer, J. Serra and A. Weiler, Effective field theory of gravity to all orders, \href{https://doi.org/10.1007/JHEP05(2020)083}{JHEP \textbf{05}, 083 (2020)}, \href{https://arxiv.org/abs/1908.08050}{arXiv:1908.08050}.
\bibitem{deRham} C. de Rham, J. Francfort and J. Zhang, Black hole gravitational waves in the effective field theory of gravity, \href{https://doi.org/10.1103/PhysRevD.102.024079}{Phys. Rev. D \textbf{102}, 024079 (2020)}, \href{https://arxiv.org/abs/2005.13923v3}{arXiv:2005.13923v3}.
\bibitem{Cardoso} V. Cardoso, M. Kimura, A. Maselli and L. Senatore, Black holes in an effective field theory extension of general relativity, \href{https://doi.org/10.1103/PhysRevLett.121.251105}{Phys. Rev. Lett. \textbf{121}, 251105 (2018)}. Erratum, \href{https://doi.org/10.1103/PhysRevLett.131.109903}{Phys. Rev. Lett. \textbf{131}, 109903 (2023)}, \href{https://arxiv.org/abs/1808.08962v3}{arXiv:1808.08962v3}.
\bibitem{CanoSlow} P. A. Cano, K. Fransen, T. Hertog and S. Maenaut, Gravitational ringing of rotating black holes in higher-derivative gravity, \href{https://doi.org/10.1103/PhysRevD.105.024064}{Phys. Rev. D \textbf{105}, 024064 (2022)}, \href{https://arxiv.org/abs/2110.11378v2}{arXiv:2110.11378v2}.
\bibitem{CanoWave} P. A. Cano, F. Fucito, J. F. Morales and A. Ruip\'erez, Gravitational waveforms from binaries in higher-derivative gravity, \href{https://doi.org/10.1103/c6w8-zxbt}{Phys. Rev. D \textbf{114}, 104048 (2026)}, \href{https://arxiv.org/abs/2606.07070}{arXiv:2606.07070}.
\bibitem{CanoTeuk} P. A. Cano, K. Fransen, T. Hertog and S. Maenaut, Universal Teukolsky equations and black hole perturbations in higher-derivative gravity, \href{https://doi.org/10.1103/PhysRevD.108.024040}{Phys. Rev. D \textbf{108}, 024040 (2023)}, \href{https://arxiv.org/abs/2304.02663}{arXiv:2304.02663}.
\bibitem{LiTeuk} D. Li, P. Wagle, Y. Chen and N. Yunes, Perturbations of spinning black holes beyond general relativity: Modified Teukolsky equation, \href{https://doi.org/10.1103/PhysRevX.13.021029}{Phys. Rev. X \textbf{13}, 021029 (2023)}, \href{https://arxiv.org/abs/2206.10652}{arXiv:2206.10652}.
\bibitem{BuenoGQTG} P. Bueno, P. A. Cano, J. Moreno and A. Murcia, All higher-curvature gravities as generalized quasi-topological gravities, \href{https://doi.org/10.1007/JHEP11(2019)062}{JHEP \textbf{11}, 062 (2019)}, \href{https://arxiv.org/abs/1906.00987}{arXiv:1906.00987}.
\bibitem{DeserRyzhov} S. Deser and A. V. Ryzhov, Curvature invariants of static spherically symmetric geometries, \href{https://doi.org/10.1088/0264-9381/22/16/012}{Class. Quantum Grav. \textbf{22}, 3315 (2005)}, \href{https://arxiv.org/abs/gr-qc/0505039}{arXiv:gr-qc/0505039}.
\bibitem{Bueno} P. Bueno, P. A. Cano and R. A. Hennigar, Regular black holes from pure gravity, \href{https://doi.org/10.1016/j.physletb.2025.139260}{Phys. Lett. B \textbf{861}, 139260 (2025)}, \href{https://arxiv.org/abs/2403.04827}{arXiv:2403.04827}.
\bibitem{Chen} F. Chen, Quasi-topological gravities on general spherically symmetric metric, \href{https://doi.org/10.1007/JHEP03(2023)055}{JHEP \textbf{03}, 055 (2023)}, \href{https://arxiv.org/abs/2301.00235}{arXiv:2301.00235}.
\bibitem{ParamRingdown} V. Cardoso, M. Kimura, A. Maselli, E. Berti, C. F. B. Macedo and R. McManus, Parametrized black hole quasinormal ringdown. I. Decoupled equations for nonrotating black holes, \href{https://doi.org/10.1103/PhysRevD.99.104077}{Phys. Rev. D \textbf{99}, 104077 (2019)}, \href{https://arxiv.org/abs/1901.01265}{arXiv:1901.01265}.
\bibitem{KimuraParam} M. Kimura, Note on the parametrized black hole quasinormal ringdown formalism, \href{https://doi.org/10.1103/PhysRevD.101.064031}{Phys. Rev. D \textbf{101}, 064031 (2020)}, \href{https://arxiv.org/abs/2001.09613}{arXiv:2001.09613}.
\bibitem{volkel22a} S. H. V\"olkel, N. Franchini and E. Barausse, Theory-agnostic reconstruction of potential and couplings from quasinormal modes, \href{https://doi.org/10.1103/PhysRevD.105.084046}{Phys. Rev. D \textbf{105}, 084046 (2022)}, \href{https://arxiv.org/abs/2202.08655}{arXiv:2202.08655}.
\bibitem{volkel22b} S. H. V\"olkel, N. Franchini, E. Barausse and E. Berti, Constraining modifications of black hole perturbation potentials near the light ring with quasinormal modes, \href{https://doi.org/10.1103/PhysRevD.106.124036}{Phys. Rev. D \textbf{106}, 124036 (2022)}, \href{https://arxiv.org/abs/2209.10564}{arXiv:2209.10564}.
\bibitem{companion} X.-H. Feng and J. Peng, What Schwarzschild ringdown can and cannot reveal about gravity, \href{https://arxiv.org/abs/2611.40829}{arXiv:2611.40829 [gr-qc]} (2026).
\bibitem{ParityOdd} J. Peng and X.-H. Feng, Universal master equations for Schwarzschild perturbations in parity-violating curvature EFTs, \href{https://arxiv.org/abs/2612.16602}{arXiv:2612.16602 [gr-qc]} (2026).
\bibitem{CriadoPV} J. C. Criado and M. P\'erez-Victoria, Field redefinitions in effective theories at higher orders, \href{https://doi.org/10.1007/JHEP03(2019)038}{JHEP \textbf{03}, 038 (2019)}, \href{https://arxiv.org/abs/1811.09413}{arXiv:1811.09413}.
\bibitem{NewmanPenrose} E. Newman and R. Penrose, An approach to gravitational radiation by a method of spin coefficients, \href{https://doi.org/10.1063/1.1724257}{J. Math. Phys. \textbf{3}, 566 (1962)}.
\bibitem{Baker} J. Baker and M. Campanelli, Making use of geometrical invariants in black hole collisions, \href{https://doi.org/10.1103/PhysRevD.62.127501}{Phys. Rev. D \textbf{62}, 127501 (2000)}.
\bibitem{SchEFT} \texttt{SchEFT}, Mathematica package and user guide, available as ancillary files to \href{https://arxiv.org/abs/2612.16602}{arXiv:2612.16602}.
\bibitem{FengPeng2024} X.-H. Feng and J. Peng, Axial gravitational perturbations of slowly rotating compact objects in general relativity and beyond, \href{https://doi.org/10.1103/PhysRevD.110.064078}{Phys. Rev. D \textbf{110}, 064078 (2024)}, \href{https://arxiv.org/abs/2404.16437}{arXiv:2404.16437}.
\bibitem{ParkerSimon} L. Parker and J. Z. Simon, Einstein equation with quantum corrections reduced to second order, \href{https://doi.org/10.1103/PhysRevD.47.1339}{Phys. Rev. D \textbf{47}, 1339 (1993)}.
\bibitem{BuenoStability} P. Bueno, P. A. Cano and R. A. Hennigar, On the stability of Einsteinian cubic gravity black holes in EFT, \href{https://doi.org/10.1088/1361-6382/ad4f41}{Class. Quantum Grav. \textbf{41}, 137001 (2024)}, \href{https://arxiv.org/abs/2306.02924}{arXiv:2306.02924}.
\bibitem{CPM} C. T. Cunningham, R. H. Price and V. Moncrief, Radiation from collapsing relativistic stars. I. Linearized odd-parity radiation, \href{https://doi.org/10.1086/156413}{Astrophys. J. \textbf{224}, 643 (1978)}.
\bibitem{LenziReconstruction} M. Lenzi and C. F. Sopuerta, Gauge-independent metric reconstruction of perturbations of vacuum spherically-symmetric spacetimes, \href{https://doi.org/10.1103/PhysRevD.109.084030}{Phys. Rev. D \textbf{109}, 084030 (2024)}.
\bibitem{NojiriOdintsov} S. Nojiri and S. D. Odintsov, Modified Gauss--Bonnet theory as gravitational alternative for dark energy, \href{https://doi.org/10.1016/j.physletb.2005.10.010}{Phys. Lett. B \textbf{631}, 1 (2005)}, \href{https://arxiv.org/abs/hep-th/0508049}{arXiv:hep-th/0508049}.
\bibitem{LeaverResponse} E. W. Leaver, Spectral decomposition of the perturbation response of the Schwarzschild geometry, \href{https://doi.org/10.1103/PhysRevD.34.384}{Phys. Rev. D \textbf{34}, 384 (1986)}. Erratum, \href{https://doi.org/10.1103/PhysRevD.38.725}{Phys. Rev. D \textbf{38}, 725 (1988)}.
\bibitem{SilvaExcitation} H. O. Silva, G. Tambalo, K. Glampedakis and K. Yagi, Quasinormal modes and their excitation beyond general relativity. II. Isospectrality loss in gravitational waveforms, \href{https://doi.org/10.1103/lgfg-lvjn}{Phys. Rev. D \textbf{113}, 084012 (2026)}.
\bibitem{AntoniouQNM2025} G. Antoniou, L. Gualtieri and P. Pani, Gravitational quasinormal modes of black holes in quadratic gravity, \href{https://doi.org/10.1103/PhysRevD.111.064059}{Phys. Rev. D \textbf{111}, 064059 (2025)}, \href{https://arxiv.org/abs/2412.15037}{arXiv:2412.15037}.
\bibitem{AntoniouSuppression2026} G. Antoniou, L. Gualtieri and P. Pani, Nonperturbative suppression of beyond-general-relativity effects in quadratic gravity, \href{https://doi.org/10.1103/8r69-19zy}{Phys. Rev. D \textbf{113}, 124068 (2026)}, \href{https://arxiv.org/abs/2604.01631}{arXiv:2604.01631}.
\end{thebibliography}
\end{document}